\documentclass{aa}  

\usepackage{graphicx}
\usepackage{txfonts}
\usepackage{subcaption}
\usepackage{lscape}
\usepackage{placeins}
\usepackage[colorlinks=true, allcolors=blue]{hyperref}
\usepackage{siunitx}
\usepackage{booktabs}

\usepackage{cleveref}
\crefname{figure}{Fig.}{Figs.}
\Crefname{figure}{Figure}{Figures}
\crefname{equation}{Eq.}{Eqs.}
\Crefname{equation}{Equation}{Equations}
\crefname{section}{Sect.}{Sects.}
\Crefname{section}{Section}{Sections}
\crefname{subsection}{Sect.}{Sects.}
\Crefname{subsection}{Section}{Sections}
\crefname{table}{Table}{Tables}
\Crefname{table}{Table}{Tables}

\begin{document}

   \renewcommand{\makeLineNumber}{}

   \title{The Bi-O edge wavefront sensor: laboratory validation}

    \author{
      F. Leroux\inst{1,2}\corrauth{francois.leroux@onera.fr},
      C.-T. Héritier\inst{1,2},
      C. Vérinaud\inst{3},
      V. Chambouleyron\inst{2},
      R. J.-L. Fétick\inst{1,2},
      M. Kasper\inst{3},
      S. Y. Haffert\inst{4,5},
      R. Landman\inst{6},
      D. Doelman\inst{7},
      F. Snik\inst{4,6}
      and T. Fusco\inst{1,2}
    }
    \authorrunning{Leroux et al.}
   \institute{DOTA, ONERA, 13330, Salon-de-Provence, France\\
            \and Aix Marseille University, CNRS, CNES, LAM, Marseille, France\\
            \and European Southern Observatory (ESO), Karl Schwarzschild-str 2, 85748 Garching-bei-Muenchen, Germany\\
            \and Leiden Observatory, Leiden University, PO Box 9513, 2300 RA Leiden, The Netherlands\\
            \and Steward Observatory, The University of Arizona, 933 North Cherry Avenue, Tucson, Arizona, USA\\
            \and NOVA, Leiden University, PO Box 9513, 2300 RA Leiden, The Netherlands\\
            \and SRON, Space Research Organisation Netherlands, Leiden, The Netherlands\\}

    \date{Received September 8, 2026 / Accepted December 9, 2026}
 
   \abstract
   {Fourier-filtering wavefront sensors (FFWFSs) have become widely used in extreme adaptive optics (XAO) because of their high sensitivity, which enables wavefront sensing on fainter targets and allows adaptive optics (AO) systems to operate at higher loop frequencies. Among these, the modulated pyramid wavefront sensor has become a key technology for most first-light instruments of the extremely large telescopes (ELTs).}
   {This paper presents the first experimental implementation of the Bi-O edge (bi-orthogonal Foucault knife-edge) wavefront sensor in the laboratory. This new FFWFS concept aims to provide higher sensitivity within the linear regime than the widely used modulated pyramid while maintaining a relatively large linear range without requiring dynamic modulation. It achieves both objectives by replacing the dynamic modulation with a static, lossless amplitude Fourier filtering.}
   {The Bi-O edge filtering is implemented through a polarisation-based method using Wollaston prisms and a static patterned liquid-crystal (PLC) array. Turbulence generation and wavefront correction are both achieved using a spatial light modulator (SLM). To validate the Bi-O edge concept, we developed a numerical twin of our experimental setup using Object-Oriented Python Adaptive Optics (OOPAO), an end-to-end adaptive optics simulation package.}
   {We present experimental sensitivity and linearity curves, as well as a closed-loop demonstration under realistic turbulence conditions. We compare these results with those from our numerical twin.}
   {We report the first experimental demonstration of the Bi-O edge wavefront sensor in the laboratory. Our experimental results validate the high sensitivity of Bi-O edge Fourier-filtering predicted by theory, and we show that the wavefront sensor behaviour on the prototype bench matches end-to-end simulations. These results support the potential of the Bi-O edge for future XAO applications.}

   \keywords{Instrumentation: adaptive optics -- Instrumentation: high angular resolution -- Turbulence -- polarisation}
   
   \maketitle
   
    \section{Introduction}
    
        Adaptive optics (AO) systems, first demonstrated for astronomy in the 1990s, are now becoming the baseline for ground-based observatories~\citep{davies2012}. Today, the quest for direct imaging of rocky, Earth-like exoplanets, which are faint and located close to their host stars, requires a new generation of adaptive optics systems to enable upcoming extremely large telescopes (ELTs) to operate near their diffraction limit~\citep{kasper2021}.
        
        Achieving such extreme adaptive optics (XAO) performance requires highly sensitive wavefront sensors (WFSs), capable of providing reliable wavefront measurements with fewer photons, thereby enabling higher AO loop frequencies.
        Fourier-filtering wavefront sensors (FFWFSs), such as the pyramid wavefront sensor (PWFS)~\citep{ragazzoni1996}, which is the baseline WFS for most ELTs first-light instruments, exhibit high sensitivity at the expense of a limited dynamic range. The original concept of the pyramid sensor incorporates a dynamic device, which causes the point spread function (PSF) to describe a circular trajectory around the pyramid tip during one detector integration, through a tip/tilt modulation in the pupil plane. This modulation increases the dynamic range for phase aberrations corresponding to spatial frequencies lower than the modulation radius (low-order modes), at the cost of a reduced sensitivity~\citep{ragazzoniPyramidWavefrontSensor2002, chambouleyron2020}.
        
        However, \citet{verinaud2024a} showed that this circular modulation has a fundamental drawback: it prevents a fraction of the photons carrying phase information from contributing to the wavefront-sensing signal. As a result, the sensitivity of the modulated pyramid is reduced even for spatial frequencies higher than the spatial frequency range affected by the modulation (high-order modes), without providing additional benefits in terms of dynamic range.
        
        To overcome this drawback, the ideal solution would be to operate the pyramid wavefront sensor without modulation, thereby recovering high sensitivity for all spatial frequencies. Recently, unmodulated pyramid wavefront sensing has been demonstrated on-sky on 6–8 m-class telescopes using non-linear and data-driven wavefront reconstruction approaches~\citep{landman2025}. However, the scalability of these approaches to the substantially larger wavefront aberrations requirements and number of corrected modes of the 30–40 m-class ELTs remains to be demonstrated. Moreover, dealing with adverse environmental conditions (dome seeing, wind-shake events, control transients, vibrations, etc.) or lower Strehl AO (e.g. wavefront sensing in the visible) may still benefit from an extended dynamic range for low-order modes. This motivates the development of the grey Bi-O edge (bi-orthogonal Foucault knife-edge) wavefront sensor, proposed in \citet{verinaud2024a} and hereafter referred to as Bi-O edge. The Bi-O edge aims to preserve the high sensitivity of the unmodulated pyramid for the high-order modes while enabling, as does the modulated pyramid, a trade-off between sensitivity and dynamic range for low-order modes. Like the pyramid, the Bi-O edge converts the wavefront phase information into measurable irradiance variations using Foucault knife-edge (FKE) Fourier-filtering. Unlike the pyramid, which uses a single focal-plane filtering to distribute the light into its four pupil images, the Bi-O edge requires the beam to be split in two and focused onto two distinct focal planes. In each focal plane, the light is then distributed into two pupil images, as in a standard FKE test, resulting also in four pupil images in total. To extend the sensor's dynamic range, the circular tip/tilt modulation of the modulated pyramid is replaced in the Bi-O edge concept by a static and lossless amplitude Fourier-filtering. This approach ensures a more efficient use of photons, thereby enabling higher sensitivity within the linear regime. Furthermore, it eliminates the need for dynamic components in the optical path, which improves operability and reduces costs. However, since the Bi-O edge may exhibit a different linear range than the modulated pyramid, it should be viewed not as a direct improvement over the modulated pyramid, but as an alternative offering a different trade-off between sensitivity and linearity.
        
        This static filtering is achieved through a linear intensity transmission gradient in the focal plane (the so-called grey area). Several closely related concepts rely on similar principles, including the Phase Visualization (PV) sensor~\citep{horwitz1994}, the Optical Differentiation Wavefront Sensor (ODWFS)~\citep{oti2003}, the Yet Another Wavefront Sensor (YAWFS)~\citep{Gendron2007} and the Generalized Optical Differentiation Wavefront Sensor (G-ODWFS)~\citep{haffert2016}, which generalizes the preceding approaches. In these sensors, the grey area spans a large fraction of the focal plane. The key distinction of the Bi-O edge is that this grey area is deliberately kept narrow, spanning only a few diffraction diameters, meaning a distance comparable to the modulation diameter of a modulated pyramid wavefront sensor. This narrow grey area allows the Bi-O edge to simultaneously achieve high sensitivity and an extended dynamic range. For low-order modes, increasing the Bi-O edge grey area width reduces the sensitivity while increasing the dynamic range, similarly to the effect of increasing the modulation radius of a modulated pyramid wavefront sensor, but without affecting the sensitivity of sufficiently high-order modes. In both cases, increasing the grey width or modulation radius also shifts the transition between low- and high-order modes towards higher spatial frequencies. However, as the Bi-O edge mask is a static component, its grey area width cannot be adjusted in real time, unlike the modulation radius of the pyramid.
        
        Although the Bi-O edge concept is highly promising from a theoretical and numerical perspective, its experimental implementation is challenging, requiring the precise fabrication and alignment of polarisation components. Until now, the concept has been studied only through analytical models and end-to-end simulations. In this paper, we present the first experimental implementation of the Bi-O edge concept on a monochromatic test bench, demonstrating its feasibility. The technical implementation of the Bi-O edge filtering investigated in this work is directly inspired by \citet{Gendron2007} and \citet{haffert2016}, who both proposed methods to perform intensity focal-plane filtering without photon loss by exploiting the polarisation properties of light. Our Bi-O edge mask prototype~\citep{verinaud2024b} consists of a patterned liquid-crystal (PLC) optical element, enabling polarisation control in the focal plane. The use of such optical components as Fourier filters for wavefront sensing has already been demonstrated on-sky~\citep{haffert2018, dekany2022}.
        
        In \cref{sec:experimental_implementation}, we briefly review the Bi-O edge Fourier-filtering concept and describe in detail the polarisation-based implementation investigated in this work. In \cref{sec:bioedge_bench}, we describe our experimental setup and discuss its limitations, with a particular emphasis on its suitability for on-sky deployment. We also present the numerical twin developed to validate the experimental measurements. In \cref{sec:results}, we characterise our prototype through interaction matrix analysis, sensitivity curves and linearity curves. We also demonstrate the ability of the Bi-O edge to operate in closed loop under realistic turbulence conditions. We compare each experimental result with numerical end-to-end simulations. Finally, in \cref{sec:perspectives}, we discuss the remaining theoretical questions and outline future developments of the Bi-O edge wavefront sensor.

    \section{Practical implementation of the Bi-O edge concept}
    \label{sec:experimental_implementation}
    \FloatBarrier
    
        \subsection{Bi-O edge concept}
        
            \begin{figure}[ht]
                \centering
                \includegraphics[width=\hsize]{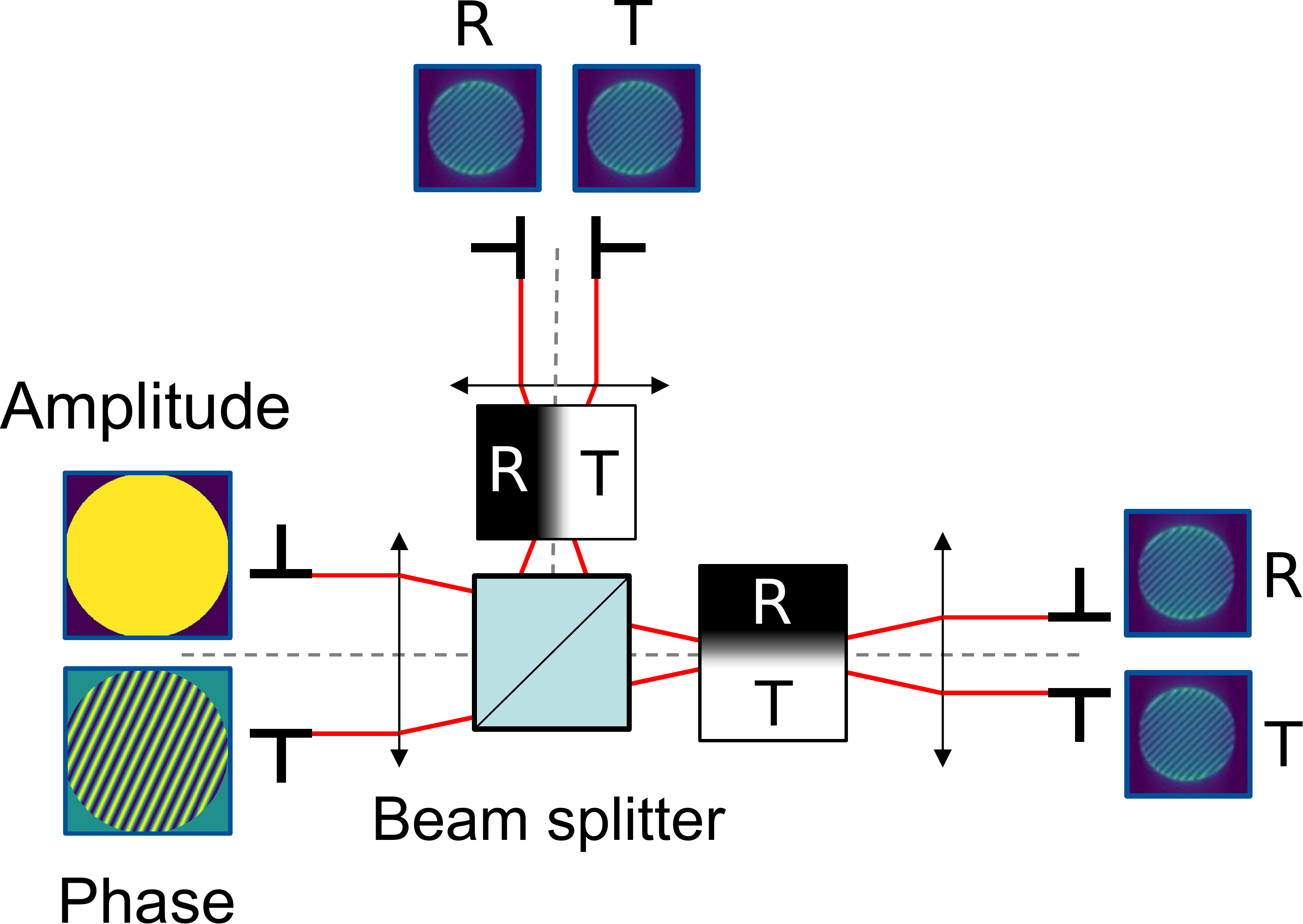}
                \caption{Schematic view of the Bi-O edge Fourier filtering. In each focal plane, black areas in the Fourier filters reflect light towards one pupil whereas white areas transmit light towards another pupil. The grey areas exhibit a transmission/reflection profile that varies linearly in intensity over a few diffraction diameters, reaching a 50\% transmission/50\% reflection ratio at the centre.}
                \label{fig:bioedge_filtering_concept}
            \end{figure}
            
            \begin{figure}[ht]
                \centering
                \includegraphics[width=\hsize]{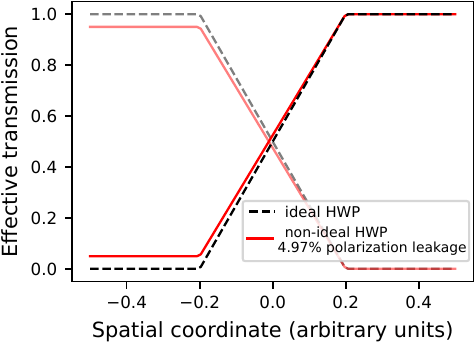}
                \caption{Effective Fourier-filtering experienced by the Bi-O edge pupils. The dashed black and solid red curves correspond to the focal plane transmissions experienced by one of the Bi-O edge pupils for an ideal mask and for a mask with a 4.97\% polarisation leakage factor, respectively. The transparent curves show the focal plane transmissions experienced by the complementary Bi-O edge pupil, outlining energy conservation in both cases.}
                \label{fig:retardance_deviation_filtering_impact}
            \end{figure}
            
            An extensive theoretical description of the Bi-O edge filtering is provided in \citet{verinaud2024a}. The concept relies on two orthogonal FKE tests, in which the light falling on half of the focal plane is fully blocked to convert phase aberrations into measurable intensity variations. Performing the two tests in orthogonal directions and in separate focal planes provides sensitivity to phase aberrations of arbitrary orientation. As illustrated in \cref{fig:bioedge_filtering_concept}, this Fourier-filtering can be implemented without photon loss by means of a reflection/transmission design. Unlike a conventional FKE test, in which the transition between the reflective and transmissive regions is abrupt, the Bi-O edge filters feature a reflectivity gradient that varies linearly in intensity with the spatial coordinate over a distance of a few diffraction diameters. The corresponding effective transmission experienced in the Fourier plane by each of the four Bi-O edge output beams is shown by the black dashed curve in \cref{fig:retardance_deviation_filtering_impact}. This smooth transition enables a trade-off between sensitivity to low-order modes and dynamic range.
            
            The optical implementation illustrated in \cref{fig:bioedge_filtering_concept}, based on reflective and transmissive optics, is difficult to realise in practice because fabricating a reflectivity gradient over such a small spatial scale is challenging. Moreover, the focal-plane masks would have to be slightly tilted to separate the reflected beams from the incident beams and make the corresponding pupil planes accessible. As a result, the masks would no longer be exactly located in the Fourier plane, leading to deviations from the intended Fourier-filtering. Furthermore, the four optical channels would need to be recorded simultaneously, requiring four synchronised detectors. Because of these limitations, we chose to investigate in this paper a polarisation-based implementation of the Bi-O edge concept.
        
        \subsection{Polarisation-based implementation}
        \label{subsec:pol_implementation}
        
            \begin{figure*}[ht]
                \centering
                \includegraphics[width=0.99\hsize]{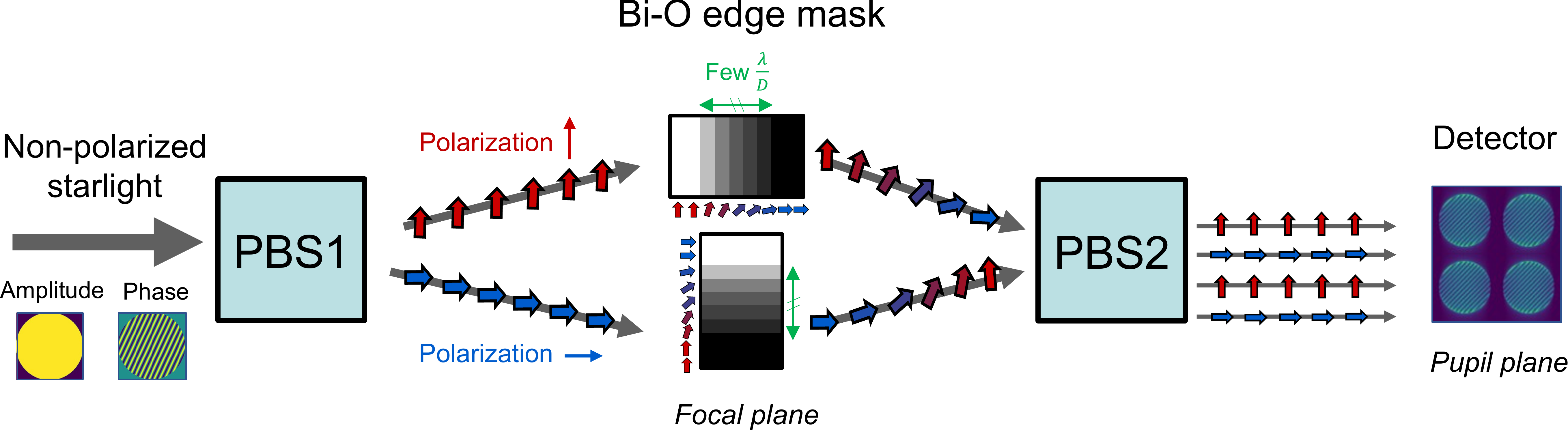}
                \caption{Schematic view of the polarisation-based implementation of the Bi-O edge. A first PBS is used to split the light between the two orthogonal Bi-O edge filters. Red arrows represent vertically polarised light, blue arrows represent horizontally polarised light and purple arrows represent light polarised along other directions. The Bi-O edge mask encodes the Fourier-filtering by rotating the light polarisation direction appropriately, and a second PBS is used to split the light between the four pupils, ultimately performing the Bi-O edge filtering.}
                \label{fig:bioedge_pol_imp}
            \end{figure*}
            
            \begin{figure}[ht]
                \centering
                \includegraphics[width=\hsize]{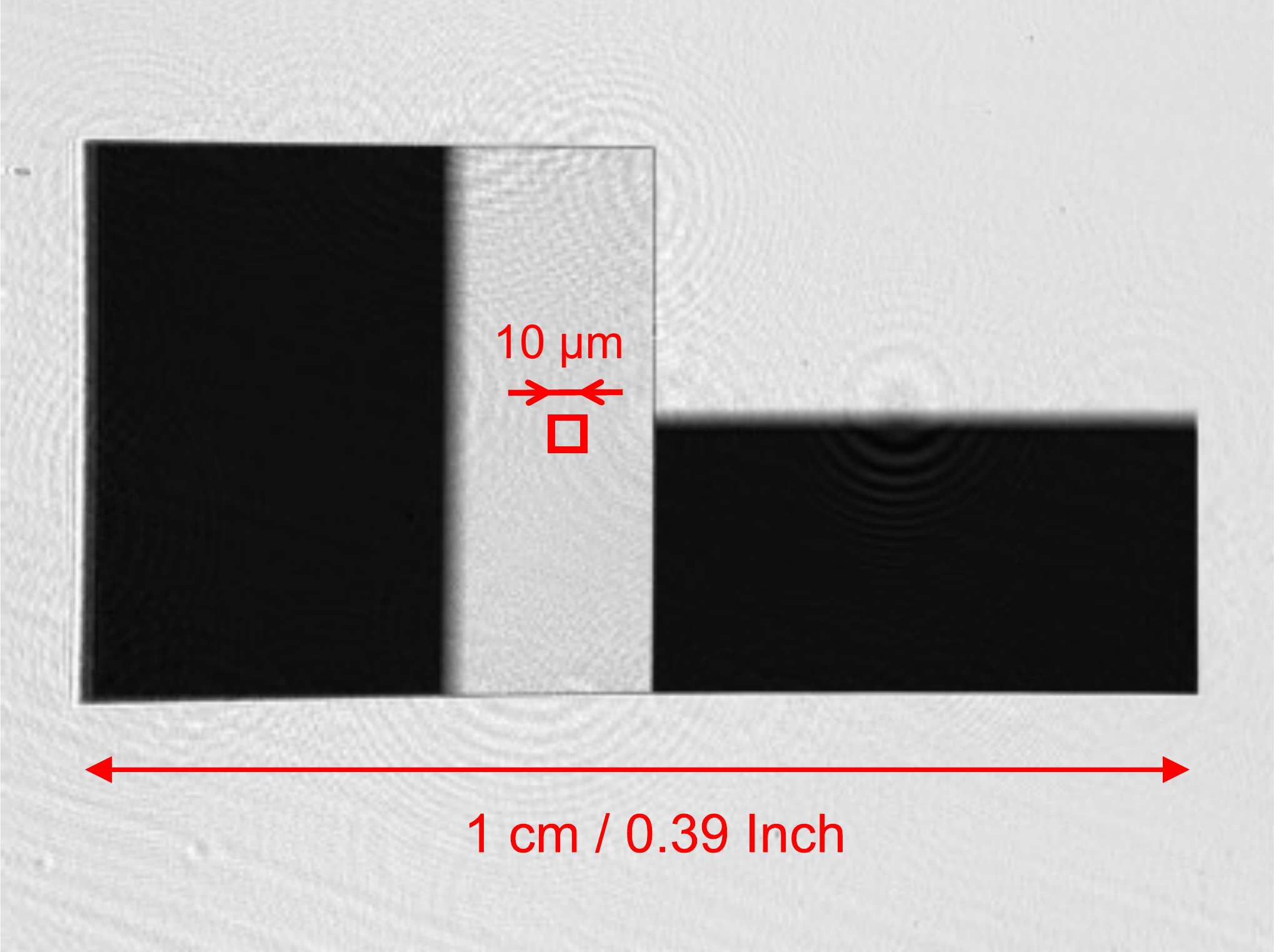}
                \caption{Picture of the Bi-O edge filters implemented on a PLC. This image was taken with the Bi-O edge mask enclosed by two linear polarisers allowing polarisation-based filtering of the PLC regions. The mask is patterned with half-wave plates (HWPs) of independent fast-axis orientations, printed at a nominal resolution of \SI{10}{\micro\metre} by \SI{10}{\micro\metre}. The red square represents one HWP and is not drawn to scale.}
                \label{fig:bioedge_mask}
            \end{figure}
            
            \begin{figure}[ht]
                \centering
                \includegraphics[width=0.99\hsize]{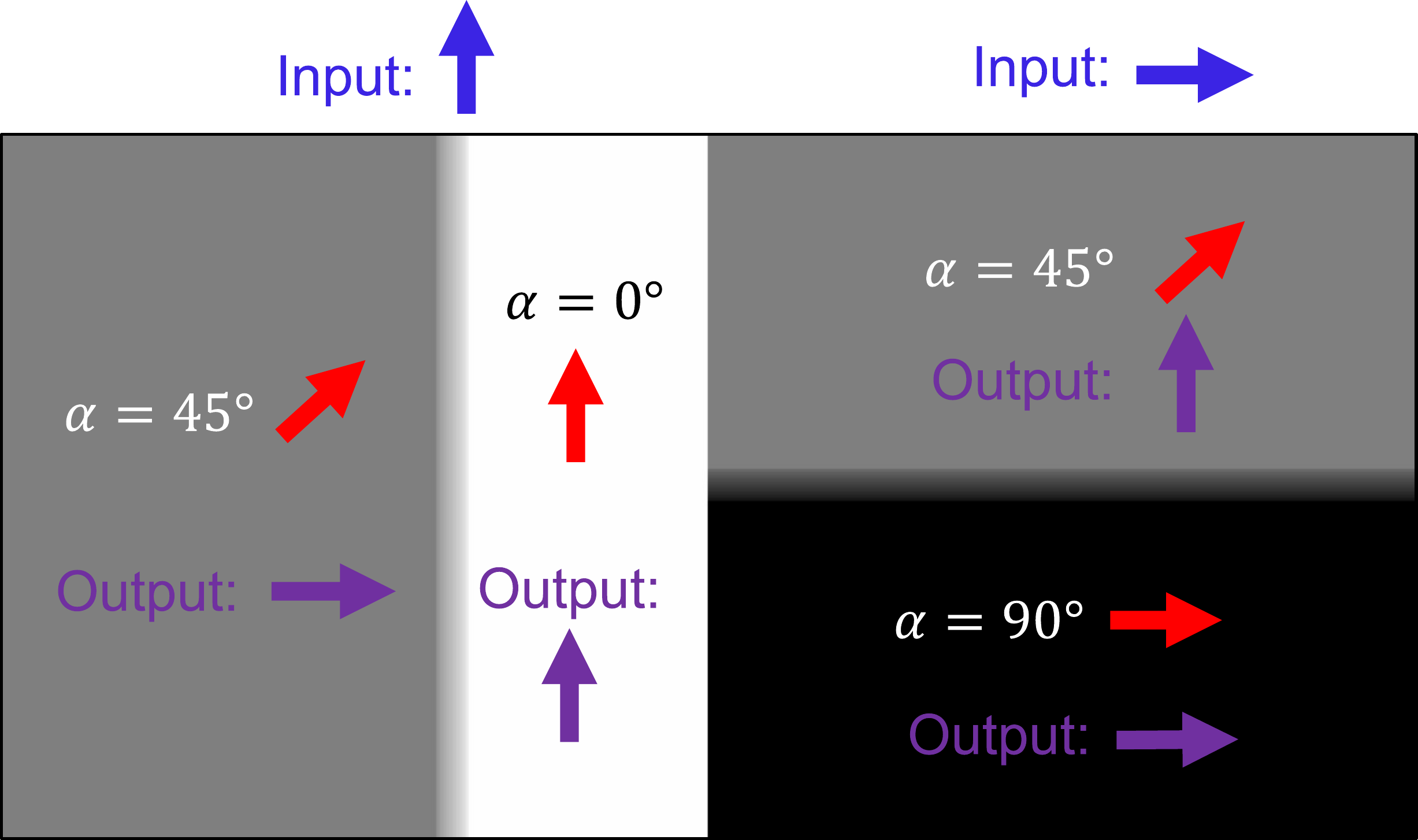}
                \caption{Schematics of the Bi-O edge mask HWP fast-axis orientation pattern. White and black correspond to fast-axis orientations of $0^\circ$ and $90^\circ$, respectively. Grey levels are used for orientation in between these two values. Red arrows indicate the HWP fast-axis orientations outside the grey area, blue arrows the two polarisation states after the first PBS (see \cref{fig:bioedge_pol_imp}), and purple arrows the polarisation states after crossing the mask.}
                \label{fig:bioedge_hwp_orientation}
            \end{figure}
            
            The principle of our polarisation-based implementation of the Bi-O edge filtering has been described in \citet{verinaud2024b} and is illustrated in \cref{fig:bioedge_pol_imp}. A first polarising beam splitter (PBS) splits the incoming light into two beams of equal intensity with orthogonal linear polarisations. These two beams are then focused onto the two orthogonal Bi-O edge filters. These filters are implemented within a single PLC, which constitutes the Bi-O edge mask. This component allows the focal plane to be tiled with half-wave plates (HWPs) with independent fast-axis orientation, each covering an area of \SI{10}{\micro\metre} by \SI{10}{\micro\metre}, as illustrated in \cref{fig:bioedge_mask}. When linearly polarised light passes through an HWP, its polarisation direction is rotated by twice the angle between the incident polarisation direction and the HWP fast axis. Therefore, this component allows the polarisation direction of incoming linearly polarised light to be rotated  by an amount that depends on the spatial coordinate in the focal plane. To obtain the expected Bi-O edge filtering, the HWP fast-axis orientations $\alpha$ were designed as illustrated in \cref{fig:bioedge_hwp_orientation}. After crossing the Bi-O edge mask, each of the two beams is then again split in two using a second PBS acting as an analyser. The resulting four beams are ultimately imaged on a detector placed in the pupil plane, similarly to the four beams exiting a pyramid mask. With this implementation, the Bi-O edge filtering is performed using a single detector and without photon loss. This optical setup is directly inspired by the G-ODWFS implementation concept described in~\citet{haffert2016} and tested on-sky in~\citet{haffert2018}.
        
        \subsection{Modelling of the Bi-O edge mask imperfections}
        \label{subsec:hwp_model}
        
            Two types of errors can affect the performance of the PLC: a retardance error (meaning a deviation from half-wave retardance) in the PLC's HWPs at the operating wavelength, and deviations from the intended HWP fast-axis orientation pattern~\citep{ruane2022, landman2026}. The manufacturer measured a deviation between the intended HWP fast-axis orientation and the effective orientation at \SI{635}{\nano\metre} of less than $1^\circ$. This error is therefore neglected in our Bi-O edge numerical model (see \cref{subsec:twin}).
            
            Regarding the retardance error, the manufacturer characterised the PLC's HWP performance through a polarisation leakage factor. This factor corresponds to the fraction of transmitted light measured when the mask is placed between two collinear polarisers, with their axes oriented at $45^\circ$ with respect to the HWPs fast axis. The leakage measured by the manufacturer, caused by a slight deviation from half-wave retardance, is 4.97\% at \SI{635}{\nano\metre}. In Appendix \ref{app:retardance_error}, we show that such deviation preserves the linear transmission profile across the grey area, while increasing the minimum transmission from 0 to 4.97\% and leaving the maximum transmission unchanged at 1, as shown in \cref{fig:retardance_deviation_filtering_impact}. The slope of the linear transmission profile is therefore slightly reduced. We included this retardance error in our numerical model by adapting the transmission profiles of the Bi-O edge filters. It is worth noting that significant improvements in the fabrication of such components have been achieved since the fabrication of our prototype, resulting in much smaller polarisation leakage (<1\%) over a large bandwidth (40\%) in the visible~\citep{landman2026}.
        
        \subsection{Validation in the laboratory}
        
            \begin{figure}[ht]
                \centering
                \includegraphics[width=\linewidth]{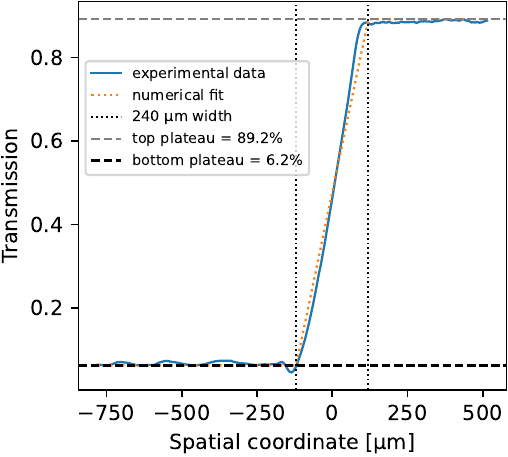}
                \caption{Transmission profile for one Bi-O edge filter. The blue curve is the transmission profile measured with the Bi-O edge mask enclosed by two linear polarisers. The orange curve is a linear fit of the experimental data. The horizontal grey and black dashed lines correspond to the fitted top and bottom transmission levels, respectively. The dotted grey vertical lines are separated by \SI{240}{\micro\metre} and indicate the location of the Bi-O edge grey area.}
                \label{fig:bioedge_mask_meas}
            \end{figure}
            
            The Bi-O edge Fourier mask is printed over a substrate of 1 inch diameter, allowing the component to be mounted in standard optical mounts. Our prototype has no anti-reflective coatings and the liquid-crystal layer is bare. However, it is possible to manufacture similar components with anti-reflective coatings and to encapsulate the liquid-crystal layer between two glass plates to improve robustness~\citep{landman2026}. Such improvements would be necessary for integration into a science-grade instrument.
            
            All measurements were performed using a laser source operating at \SI{635}{\nano\metre}, whose specifications are provided in \cref{tab:source_datasheet}. First, we measured the absolute transmission of the mask at \SI{635}{\nano\metre} using a power meter. We found a value of 92\%, in accordance with the expected transmission of an uncoated glass plate (4\% of parasitic reflections per interface). It is worth noting that this transmission loss does not affect the sensitivity analysis presented in \cref{subsec:sensitivity}, as it results in a uniform reduction of the photon flux and is therefore accounted for in the WFS measurements normalisation.
            
            Our second objective was to verify that the component implements the expected Fourier filtering. To this end, we placed the mask between two linear polarisers, and imaged it on a detector. The polarisers were intended to be oriented at 45$^\circ$ with respect to the fast axis of the HWPs located on one half of one of the two orthogonal filters composing the Bi-O edge mask (see \cref{fig:bioedge_hwp_orientation}). This configuration enables polarisation-based filtering of the patterned regions. \Cref{fig:bioedge_mask_meas} shows the measured transmission profile experienced by the linearly polarised input. This measurement confirms that the grey area of our Bi-O edge mask is \SI{240}{\micro\metre} wide and closely follows a linear profile. We expected the transmissions outside the grey area to be $100\times0.92=92\%$ for the top level and $4.97\times0.92=4.57\%$ for the bottom level, taking into account the glass transmission and the polarisation leakage. The top and bottom transmission levels measured experimentally are $89.2\%$ and $6.2\%$ respectively. The difference between the expected and measured transmission levels is primarily attributed to the limited accuracy with which the input light polarisation direction could be aligned in our setup.
            
            Having validated the filtering profile of the Bi-O edge mask, we proceed to establish an experimental setup to evaluate its performance as a wavefront sensor.

    \section{The Bi-O edge prototype bench}
    \label{sec:bioedge_bench}
    
        \subsection{Experimental setup}
        
            \begin{figure*}[ht]
                \centering
                \includegraphics[width=\textwidth]{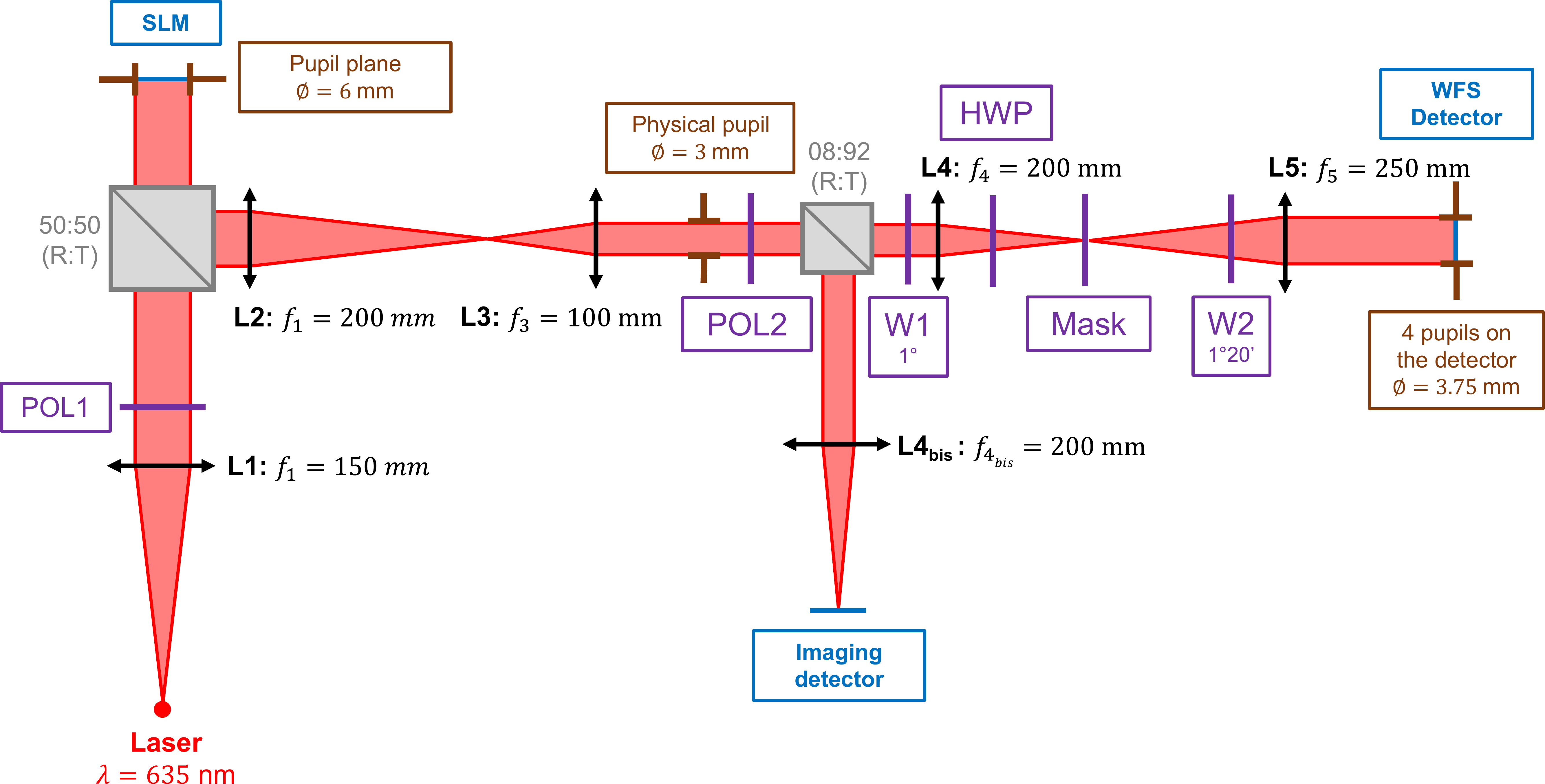}
                \caption{Bi-O edge bench optical layout.}
                \label{fig:bioedge_bench_layout}
            \end{figure*}
            
            \begin{figure*}[ht]
                \centering
                \includegraphics[width=\hsize]{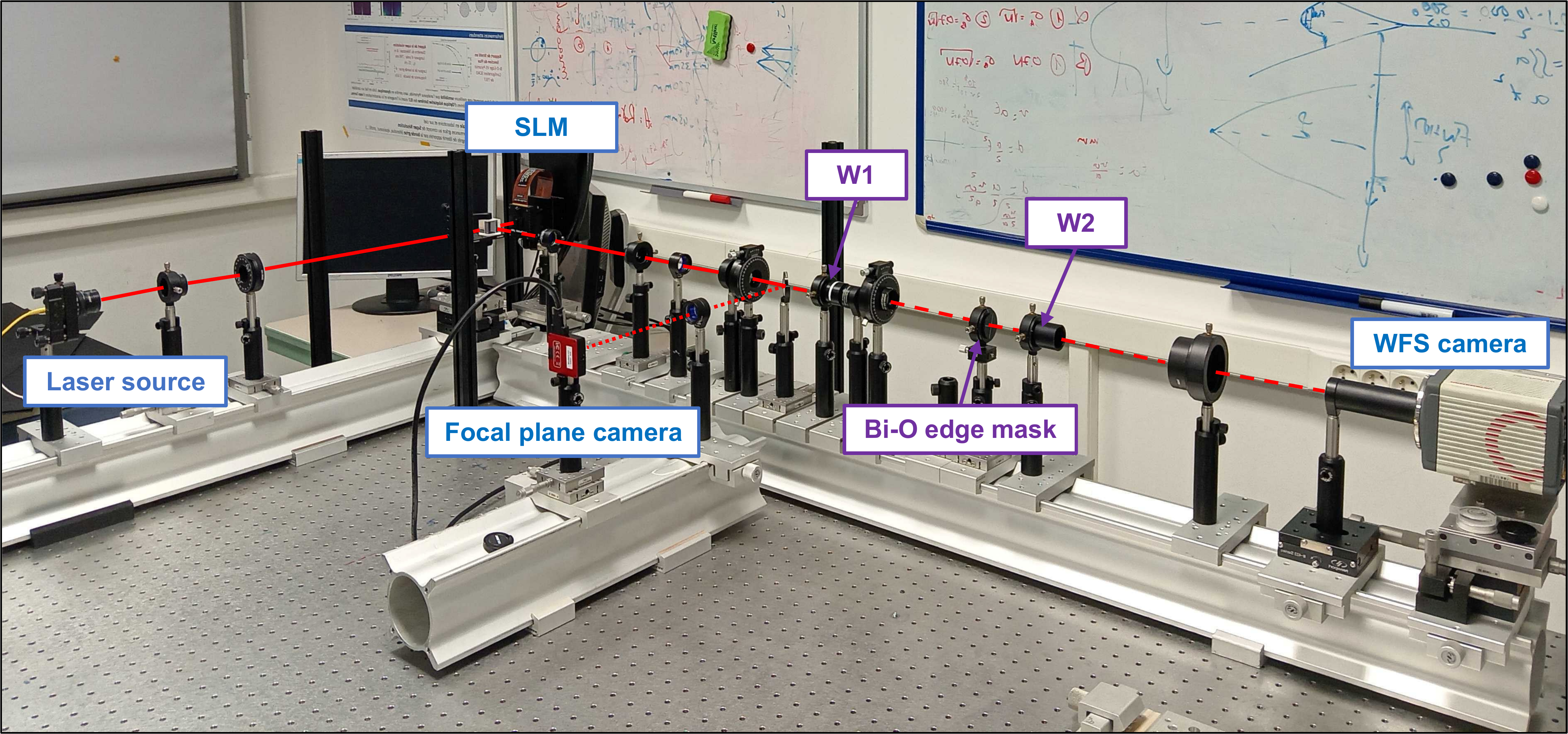}
                \caption{Picture of the Bi-O edge prototype bench. The red lines indicate the optical path. The plain line denotes the common path, the dotted line the imaging path and the dashed line the wavefront sensing path.}
                \label{fig:bioedge_bench_picture}
            \end{figure*}
            
            \Cref{fig:bioedge_bench_layout} shows the Bi-O edge prototype bench optical layout and \cref{fig:bioedge_bench_picture} shows a corresponding picture of the bench. The hardware used and its main characteristics are presented in \cref{tab:hardware_datasheets}.
            
            Our light source is a laser diode emitting at \SI{635}{\nano\metre}. A spatial light modulator (SLM) located in the pupil plane is used both to simulate atmospheric turbulence and as a deformable mirror. The beam reaches the SLM at normal incidence using a beam splitter cube, and the reflected zero-order component (i.e. the specular reflection) is used by both the wavefront sensing and the imaging paths. This setup enables the generation of high spatial frequencies in the phase with 650 pixels per pupil diameter. Because SLMs are designed to operate with linearly polarised light along a specific direction, we used the linear polariser POL1 to project our beam polarisation onto that direction.
            
            We chose to use Wollaston prisms as PBS, as it provided the most compact solution. The linear polariser POL2, placed before the first Wollaston prism W1, is used to project the light polarisation along the direction oriented at 45$^\circ$ with respect to W1 axes. This ensures that both channels at the output of W1 contain the same amount of light. This method implies losing a fraction of the incoming light because of that projection, which is not an issue since we operate on artificial light. 
            
            In an on-sky implementation, assuming that the natural guide star light is unpolarised and that the telescope and instrument optics are non-polarising, POL1 and POL2 would not be required, as unpolarised light would be split equally by W1. Even if this assumption proves too strong, because of stellar polarisation or effects coming from the telescope or the instrument optics before the splitting~\citep{holstein2020}, partially polarised incoming light before W1 would only modify the relative energy distribution between the two channels it produces. If the polarisation state of the incoming light remains static, this effect can be mitigated by modifying the optical design: rotating W1 and all subsequent optics by an appropriate angle around the optical axis would restore an equal splitting of the incoming light. If the polarisation state evolves dynamically, for example with telescope pointing, the resulting variation can instead be mitigated by appropriately normalising the wavefront sensor signal at each closed-loop iteration (see Appendix~\ref{app:pplight}).
            
            An HWP is placed before the Bi-O edge mask to allow a precise orientation of the polarisation directions of the two beams formed by W1. The role of this surface is not critical: it provides an extra degree of freedom needed for the alignment of our prototype setup, but can be discarded in the design of a science-grade instrument. Both beams exiting W1 are focused onto the Bi-O edge mask with an $f$-number of $N=66.7$. The \SI{240}{\micro\metre} grey width of the Bi-O edge mask therefore corresponds to \SI{240}{\micro\metre}$/(\lambda N)=5.67\,\lambda/D$. In practice, the experimentally measured reference PSF is slightly broader than predicted by the geometrical-optics calculation, yielding an effective grey width of $5.51\,\lambda/D$. This grey width corresponds to approximately 30 low-order modes. The pupils are highly oversampled on the detector, with 576 pixels across the pupil diameter, enabling arbitrary spatial sampling up to the detector resolution to be emulated through software binning.
    
        \subsection{Limitations of the experimental setup}
        
            \begin{figure}[ht]
                \centering
                \includegraphics[width=\hsize]{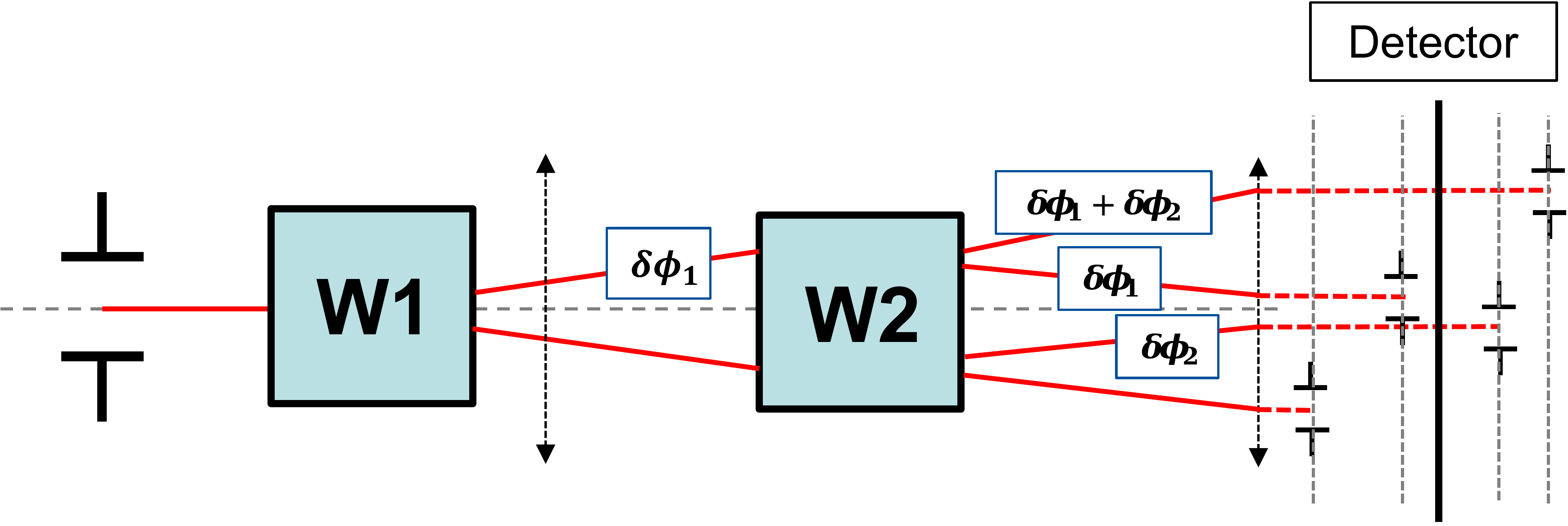}
                \caption{Schematic view of the differential optical path difference (OPD) introduced by Wollaston prisms on the Bi-O edge prototype bench, preventing a single detector from being placed at the exact pupil plane location for the four Bi-O edge pupils.}
                \label{fig:Wollaston_opd}
            \end{figure}
            
            \begin{figure}[ht]
                \centering
                \includegraphics[width=\hsize]{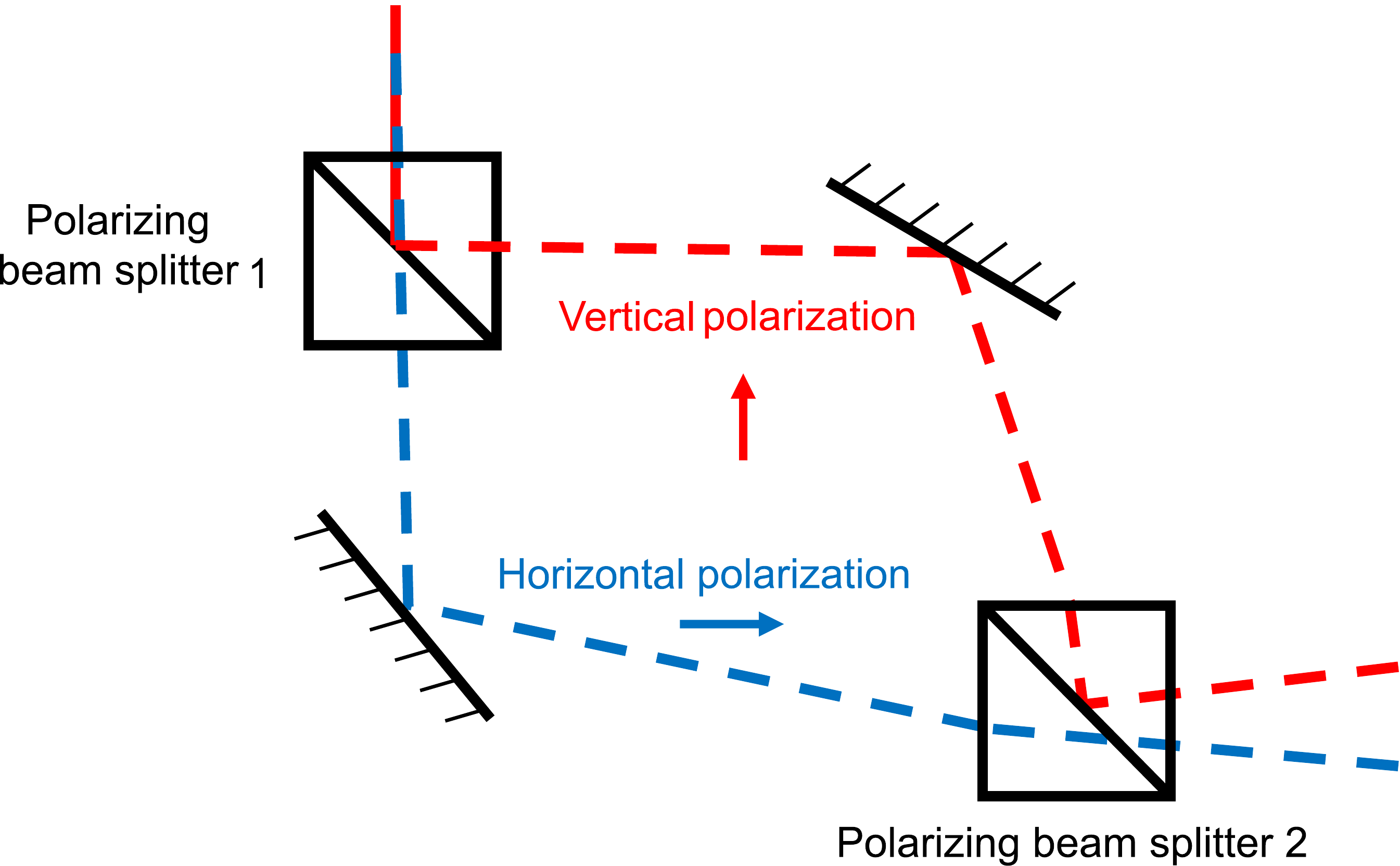}
                \caption{Schematic view of the proposed solution to replace each Wollaston prism with a pair of PBS cubes in the Bi-O edge polarisation-based implementation. The splitting angle chromaticity is greatly reduced since the beams are crossing the surfaces with an angle very close to normal incidence and the extra degrees of freedom provided by the system can be used to adjust the positioning of the four Bi-O edge pupils on a single detector. Beams angles are exaggerated for clarity.}
                \label{fig:bsc_angular}
            \end{figure}
            
            Several challenges remain to be addressed before the Bi-O edge can be deployed on-sky and operated with polychromatic light. These challenges arise from the use of Wollaston prisms to separate the polarisation states. The first issue is that the splitting angle of a Wollaston prism depends on the wavelength. This chromatic dependence has two effects:
            \begin{enumerate}
                \item It causes the two PSFs formed after W1 to be elongated in the splitting direction of W1. According to the manufacturer's documentation, for a bandwidth ranging from \SI{0.4}{\micro\metre} to \SI{1}{\micro\metre}, the splitting angle of W1 varies from 1.12° to 1°. After L4, such variation translates into an elongation of \SI{419}{\micro\metre}, which corresponds to 9.6 $\lambda/D$ at the operating wavelength of the bench, therefore preventing our setup from being used with broadband light.
                \item It creates a longitudinal chromatic blur of the wavefront sensing signals along the splitting direction of W2, causing a decrease and ultimately an extinction of the sensitivity to high-order spatial frequencies oriented in that direction.
            \end{enumerate}
            The second issue we encountered is that Wollaston prisms introduce differential aberrations on each of their output channels, causing the four pupils to be focused at slightly different depths, as illustrated in \cref{fig:Wollaston_opd}, and to be affected by astigmatism and distortion~\citep{simonWollastonPrismLarge1986}. A single detector cannot therefore be placed simultaneously at the optimal pupil plane for all four pupils. This might affect the quality of the measurements, as the extra propagation distance for each pupil is known to introduce non-linear and chromatic effects whose magnitude increases with the spatial frequency of the input phase~\citep{goodman1996}. In our prototype bench, this effect was kept sufficiently small, as demonstrated by the experimental linearity curves for the high-order modes presented in \cref{subsec:linearity}. These curves remain in close agreement with the numerical simulations, which do not account for this effect, despite these modes being the most affected by it. However, particular care should be taken when designing a new Bi-O edge optical system to ensure that sufficient degrees of freedom are available to focus all four pupils onto the same detector plane. More details and illustrations are presented in Appendix \ref{app:talbot}. To overcome these difficulties, we plan to replace each Wollaston prism with a pair of beam-splitter cubes~\citep{wardenier2017, haffert2018} in a future design for on-sky tests, as shown in \cref{fig:bsc_angular}.
    
        \subsection{Numerical twin}
        \label{subsec:twin}
        
\begin{figure}
                \centering
                \includegraphics[width=0.9\hsize]{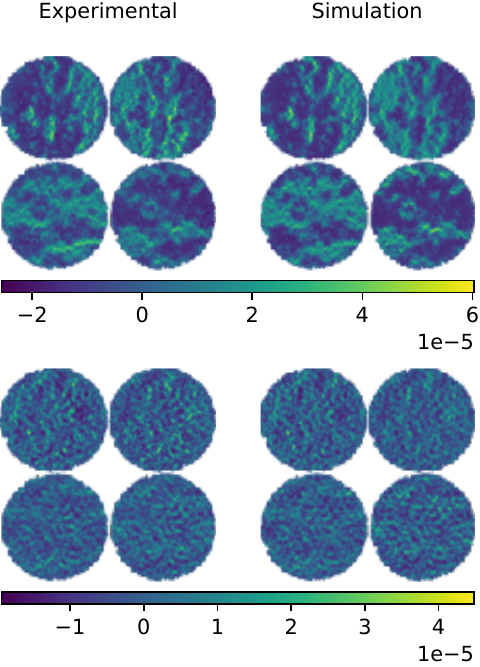}
                \caption{Experimental and simulated Bi-O edge signals in open-loop (top row) and residual (bottom row) turbulence.}
                \label{fig:twin}
            \end{figure}

            To support the interpretation of the experimental results, we developed a numerical twin of the Bi-O edge prototype bench, based on the Bi-O edge model included in the Object-Oriented Python Adaptive Optics (OOPAO) package~\citep{heritier2023}. OOPAO allows to perform end-to-end adaptive optics simulations under the Fraunhofer approximation, relying on Fast Fourier Transform (FFT) operations. The fine-tuning of the numerical twin is limited to the geometrical parameters (pupil shape and pupil location on the detector, shifts, rotation and magnification of the modal basis relative to the Bi-O edge mask). The inclusion of second-order bench effects (dust, stray light, vibrations) is out of the scope of the paper. We used the SPRINT algorithm~\citep{heritier2021} to match the geometrical parameters of our numerical twin with the experimental bench. Our numerical twin also takes into account the experimental valid pixels, and can model the Bi-O edge mask retardance error described in \cref{subsec:hwp_model}. As we performed our measurements in a high-flux regime, the simulation results presented here were computed without noise (either readout- or photon-noise).
            The Bi-O edge signals delivered by both the bench and the twin are displayed with the same colour scale in \cref{fig:twin}, for open-loop and residual turbulence conditions. The good agreement between the experimental measurements and the numerical twin predictions validates the latter and enables meaningful comparisons between experimental results and simulations throughout the remainder of this work.
            
    \section{Experimental results}
    \label{sec:results}
    
        \subsection{Interaction matrix}
        \label{subsec:imat}
            
            \begin{figure}
                \centering
                \includegraphics[width=\hsize]{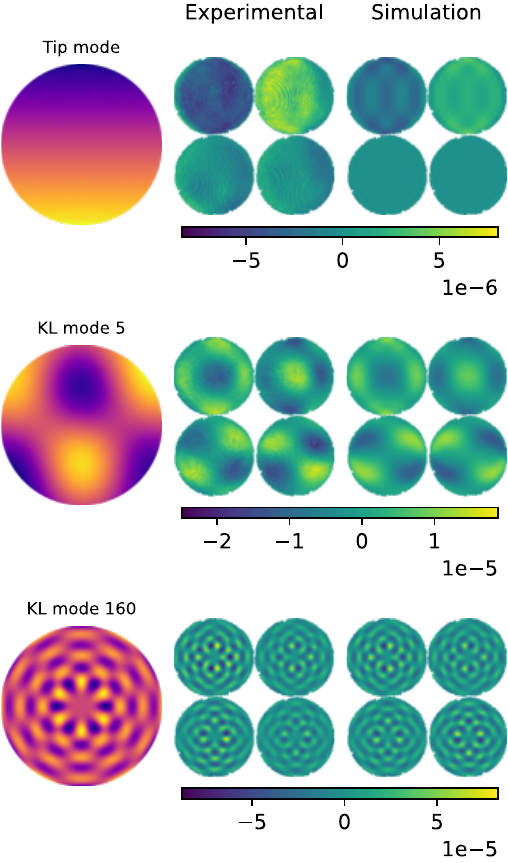}
                \caption{Experimental and simulated Bi-O edge calibration signals for low- and high-order KL modes. The tip mode is aligned with the vertical edge of the Bi-O edge, such that the top row of pupils corresponds to the horizontal edge filter, whereas the bottom row corresponds to the vertical edge filter.}
                \label{fig:interaction_matrix_visual}
            \end{figure}
            
            This section describes the calibration procedure of the Bi-O edge bench, and discusses the results obtained. Our modal basis comprises 413 Karhunen–Loève (KL) modes, computed with OOPAO using the method described in \citet{verinaudcorreia2024}. Modes are indexed from zero, with the first two modes (0 and 1) defined as tip and tilt. In the Bi-O edge prototype bench, only the first 342 modes were controlled, corresponding to a deformable mirror with 20 actuators across the pupil diameter, i.e. an actuator pitch of \SI{10}{\centi\metre} for a \SI{2}{\metre} diameter telescope. Although the hardware sampling would allow a larger modal set, we adopted this set of parameters since the chosen basis already provides a representative coverage of low- and high-order modes, meaning modes made of spatial frequencies respectively lower or higher than the Bi-O edge grey area width, while adding more modes would increase computational and operational cost without significant benefit.
            
            The interaction matrix signals were measured and normalised according to the methodology presented by \citet{chambouleyron2023}. The relevant equations are recalled below for convenience. The reference intensities $I_0$ are defined according to \cref{eq:ref_intensities}:
            \begin{equation}
                I_{0} = \frac{I(\phi=0)}{N_{\mathrm{ph}}},
                \label{eq:ref_intensities}
            \end{equation}
            where $I(\phi=0)$ denotes the intensities recorded on the Bi-O edge detector for a flat wavefront in the pupil and $N_{\mathrm{ph}}$ is the total flux. We compute the differential intensities $\Delta I(\phi)$, defining the response of the Bi-O edge to a given phase $\phi$, following \cref{eq:wfs_signal}:
            \begin{equation}
                \Delta I(\phi) = \frac{I(\phi)}{N_{\mathrm{ph}}} - I_{0},
                \label{eq:wfs_signal}
            \end{equation}
            where $I(\phi)$ are the intensities recorded on the detector for that phase. We built our interaction matrix $\mathcal{D}$ through a push-pull calibration process, as defined in \cref{eq:imat,eq:imat_signal}: 
            \begin{equation}
                \mathcal{D} = [\delta I(\phi_{0}), \ldots,  \delta I(\phi_{i}), \ldots, \delta I(\phi_{N-1})],
                \label{eq:imat}
            \end{equation}
            \begin{equation}
                \delta I(\phi_i) = \frac{\Delta I(\varepsilon \phi_i) - \Delta I(-\varepsilon \phi_i)}{2\varepsilon},
                \label{eq:imat_signal}
            \end{equation}
            where $N$ is the dimension of the modal basis (342 here), $\phi_{i}$ is the $i^{th}$ mode of the modal basis normalised to 1 in standard deviation, and $\varepsilon$ is the calibration stroke in \si{\radian}.
            
            Given that low-order modes are less sensitive and have a broader linear range, the strokes chosen were \SI{0.2}{\radian} RMS for the first 3 modes, \SI{0.1}{\radian} RMS for the following 20 modes, and \SI{0.05}{\radian} RMS for the remaining higher-order modes. Measurements were averaged over 50, 20, and 10 frames for these three groups, respectively. These choices were made to maximise the signal-to-noise ratio (SNR) of the interaction matrix measurement while keeping the response within the linear regime.
            
\begin{figure}
                \centering
                \includegraphics[width=\hsize]{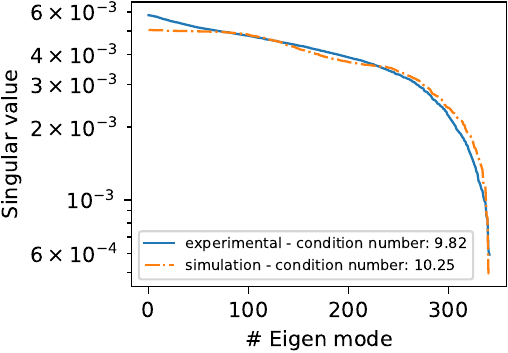}
                \caption{Experimental and simulated interaction matrix singular values.}
                \label{fig:svd}
            \end{figure}

            \Cref{fig:interaction_matrix_visual} shows the experimental interaction matrix signal next to the simulated one for a few modes (low- and high-order), with the same colour scale. The measured patterns and amplitudes are in good agreement with the simulations, despite the presence of experimental artefacts not accounted for in the model, mainly dust on the optical components. This first experimental result indicates that our prototype is performing the expected Fourier-filtering. \Cref{fig:svd} shows the singular value decomposition of both experimental and simulated interaction matrices. The eigenmodes and corresponding singular values obtained from measurements and numerical simulations are generally not expected to coincide, as they are respectively very sensitive to experimental defects and modelling assumptions. However, both sets of singular values exhibit similar trends for the experimental and simulated interaction matrices, and their condition numbers, defined as the ratio between the maximal and minimal singular value, are very close to each other. The good conditioning of the experimental interaction matrix and its agreement with the simulated one validate its use for sensitivity analyses and phase reconstruction.
            
        \subsection{Sensitivity}
        \label{subsec:sensitivity}
            
            \begin{figure}[ht]
                \centering
                \includegraphics[width=\hsize]{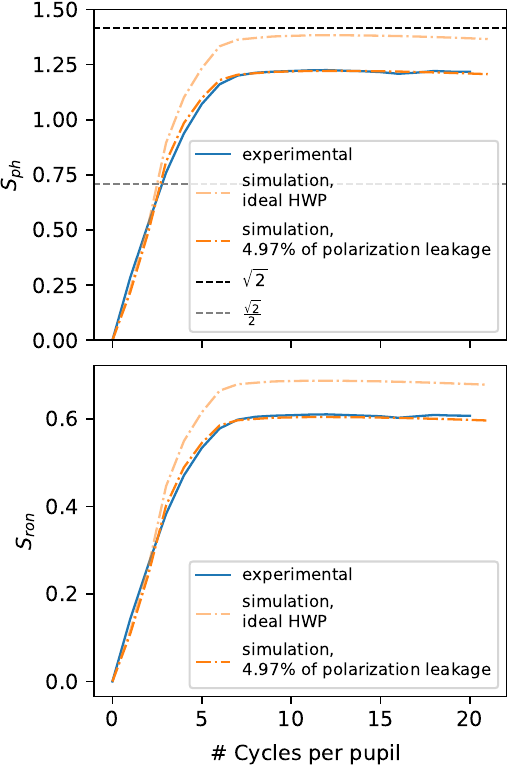}
                \caption{Bi-O edge modal sensitivities for Fourier modes. Top plot shows the sensitivity to photon noise, bottom plot shows the sensitivity to readout noise.}
                \label{fig:sensitivityFourier}
            \end{figure}
            
            \begin{figure}[ht]
                \centering
                \includegraphics[width=\hsize]{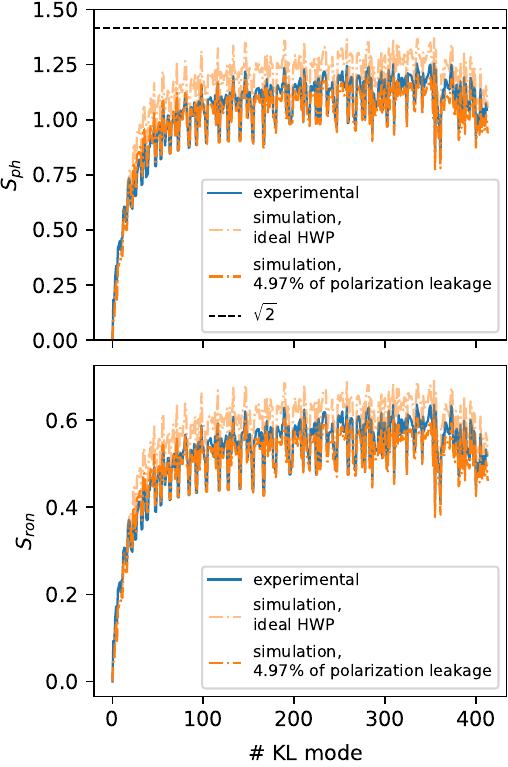}
                \caption{Bi-O edge modal sensitivities for KL modes. Top plot shows the sensitivity to photon noise, bottom plot shows the sensitivity to readout noise.}
                \label{fig:sensitivityKL}
            \end{figure}
            
            To measure experimentally the sensitivity of the Bi-O edge, we used the equations presented in \citet{chambouleyron2023}, recalled below. The sensitivity to photon noise $s_\mathrm{ph}$ for a given phase mode $\phi_i$ is given by \cref{eq:sensi_phot}:
            \begin{equation}
             s_{\mathrm{ph}}(\phi_i) 
            =\left\|\frac{\delta I(\phi_i)}{\sqrt{I_0}}\right\|_2,
            \label{eq:sensi_phot}
            \end{equation}
            where $\|\cdot\|_2$ is the L2 norm. The sensitivity to readout noise $s_\mathrm{ron}$ is given by \cref{eq:sensi_ron}: 
            \begin{equation}
             s_{\mathrm{ron}}(\phi_i) 
            =\sqrt{N_{\mathrm{sap}}}\times\left\|\delta I(\phi_i)\right\|_2,
            \label{eq:sensi_ron}
            \end{equation}
            where $N_{\mathrm{sap}}$ is the number of measurement points in the telescope pupil. The scaling factor $\sqrt{N_{\mathrm{sap}}}$ allows to compare the sensitivity to readout noise of any Fourier-filtering wavefront sensor regardless of their pupil-plane sampling, provided that they sufficiently sample the considered mode $\phi_{i}$. In the general case, there is no reason for $s_\mathrm{ph}$ and $s_\mathrm{ron}$ to be equal.
            
            The sensitivities to photon and readout-noise of a Fourier-filtering wavefront sensor relate to its noise propagation coefficients $\sigma_{\phi_i}^{2}$, expressed in \si{\radian^2}, according to \cref{eq:noise_prop}:
            \begin{equation}
                \sigma^2_{\phi_i}
                = \frac{N_{\mathrm{sap}} \times \sigma_{\mathrm{ron}}^2}{s_\mathrm{ron}^2(\phi_i) \times N_{\mathrm{ph}}^{2}}
                + \frac{1}{s_\mathrm{ph}^2(\phi_i) \times N_{\mathrm{ph}}},
                \label{eq:noise_prop}
            \end{equation}
            where $\sigma_{\mathrm{ron}}$ is the standard deviation of the readout-noise in electrons per frame per pixel. As expected, these coefficients also depend on $N_{\mathrm{ph}}$ and $N_{\mathrm{sap}}$.
            
            Information theory shows that the sensitivity to photon noise bound for any unbiased wavefront estimator is 2~\citep{paterson2008a}, and can be approached closely by some wavefront sensing concepts like the Phase-Induced Amplitude Apodization-Zernike Wavefront Sensor (PIAA-ZWFS)~\citep{haffert2023} and the bivortex wavefront sensor~\citep{chambouleyron2024}, at the cost of a severely limited dynamic range.
            
            The fundamental photon-noise sensitivity limits for pure Fourier modes are $\sqrt{2}$ for the unmodulated pyramid and $\sqrt{2}/2$ for a four-sided modulated pyramid, provided that the modulation radius is sufficiently large (above $3\,\lambda/D$)~\citep{chambouleyron2023}, and that the mode orientation is sufficiently far from the pyramid edges. These limits are representative of the sensitivity obtained for most spatial-frequency orientations. Further details on the impact of Fourier-mode orientation on sensitivity are given in Appendix~\ref{app:sensi_fourier_modes_orientation}. The fundamental photon-noise sensitivity limit of the Bi-O edge is also $\sqrt{2}$, as for these modes both the unmodulated pyramid and the Bi-O edge filtering reduce to a standard FKE test. This result has also been verified with end-to-end simulations~\citep{clareModalSensitivityDynamic2025}. Therefore, the main aim of this paper is to reach this fundamental limit experimentally in order to validate the Bi-O edge concept against theory.
            
            The comparisons of sensitivity between our numerical model and our experimental Bi-O edge are presented in \cref{fig:sensitivityFourier} for the case of Fourier modes inclined at 30° with respect to the Bi-O edge mask edges, and in \cref{fig:sensitivityKL} for the case of KL modes. It is relevant to perform the measurements using both sets of modes, as Fourier modes provide results that are easier to interpret, whereas the KL modal basis spans the full phase space and is ultimately used for wavefront control. The strong oscillations in the experimental and simulated sensitivity curves for the KL modal basis are due to the fact that each KL mode is a linear combination of pure spatial frequencies with different orders and orientations. We notice that the experimentally measured sensitivities (blue curves) are lower than those predicted by the simulation for an ideal Bi-O edge filtering (pale orange curves). Including the polarisation leakage factor of 4.97\% measured by the Bi-O edge mask manufacturer, whose net effect is to reduce the Bi-O edge sensitivity (see \cref{subsec:hwp_model}), in our numerical twin, we observe a close agreement between the simulated (orange curves) and the experimentally measured sensitivities, for both the KL and Fourier modal bases.
            
            \Cref{fig:sensitivityFourier} highlights that the experimentally measured sensitivity to photon noise plateau (high-order modes sensitivity) of the Bi-O edge is much higher than the four-sided modulated pyramid theoretical sensitivity limit of $\sqrt{2}/2$. However, this result remains incomplete, as a sensitivity comparison between two sensors should be made at equal dynamic range. A comparison of the Bi-O edge dynamic range with that of a modulated pyramid sensor is beyond the scope of this paper, but needs to be achieved in future work.
            
            In summary, the measured Bi-O edge sensitivities are consistent with theoretical expectations and are very close to the predictions of our numerical model. For high-order modes, the sensitivity to photon noise approaches the fundamental limit of $\sqrt{2}$ on the experimental prototype bench. These results experimentally demonstrate the potential of the Bi-O edge wavefront sensor: unlike the modulated pyramid its sensitivity to high-order modes approaches the fundamental limit of the FKE test, while its grey area also enables a trade-off mechanism between sensitivity and dynamic range for the low-order modes.
    
        \subsection{Dynamic range}
        \label{subsec:linearity}
            
            \begin{figure}[ht]
                \centering
                \includegraphics[width=0.99\hsize]{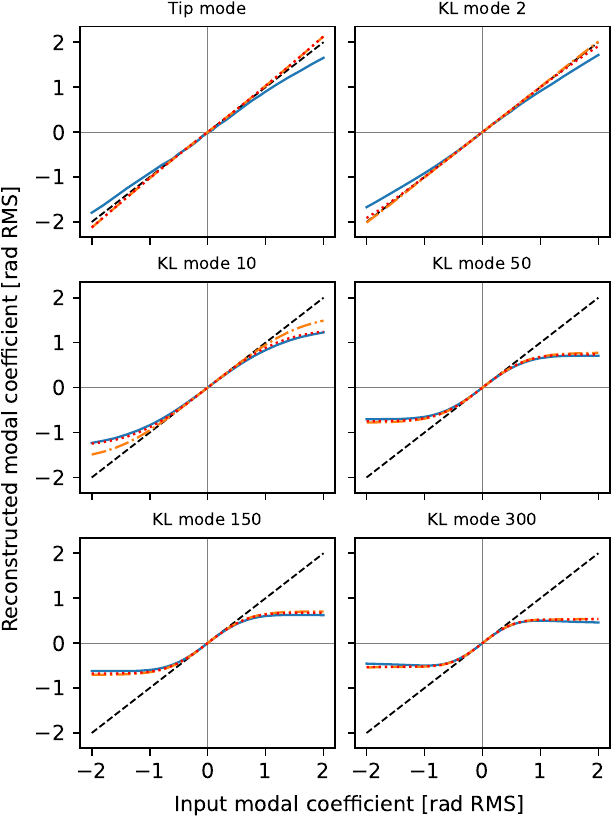}
                \caption{Experimental and simulated linearity curves for low- and high-order KL modes. The blue plain lines are measured experimentally and the orange dash-dotted lines are obtained in simulation with a grey width of $5.51\,\lambda/D$, corresponding to the experimental setup. The red dotted lines are obtained in simulation for a grey width of $4.51\,\lambda/D$, illustrating how much the grey width should be reduced to match the mode 10 experimental line.}
                \label{fig:experimental_linearity}
            \end{figure}
            
            This section addresses the linearity of the Bi-O edge by analysing its response to phase perturbations of increasing amplitudes. We used a standard least-squares reconstructor obtained by computing the pseudo-inverse of the interaction matrix. We applied a few of the calibration modes (low- and high-order) on the SLM, with modal coefficients ranging from \numrange{-2}{+2}~\si{\radian} RMS, and computed the reconstructed modes from the Bi-O edge measurements. The experimental linearity curves we obtained with this method are presented in \cref{fig:experimental_linearity}, along with the results obtained with our numerical twin. We observed a very good match between the experimental and simulated results for mode 50 and higher, and our simulated and experimental results are consistent with the simulation results published in \citet{clareModalSensitivityDynamic2025}. However, for very low-order modes, the experimentally measured Bi-O edge linear range is smaller than predicted by simulations. The linearity curves for the tip mode and for KL mode 2 were expected to follow the identity line for input modal coefficients ranging from \numrange{-2}{+2}~\si{\radian} RMS, but a deviation was observed experimentally. For low-order modes such as mode 10, a slight deviation is also observed between the measurements and the simulation prediction. We considered two possible instrumental origins of this mismatch. First, we measured that the PSFs at the Bi-O edge mask were jittering with an amplitude of approximately $0.25\,\lambda/D$ (peak-to-peak) at a frequency of 100 Hz. However, including such jitter in the simulations did not substantially change the linearity curves. Second, we tried to reduce the grey width in simulation in order to determine whether or not a modelling error of this parameter could explain the observed mismatch. We found that reducing the Bi-O edge grey width from $5.51\,\lambda/D$ to $4.51\,\lambda/D$, meaning a reduction of 18\%, was needed for the KL mode 10 simulated linearity curve to match the experimental one (see the red dotted lines in \cref{fig:experimental_linearity}). Given the magnitude of that grey width reduction and the fact that even with this new value the simulated and experimental linearity curves still do not match perfectly for the Tip mode and KL mode 2, we consider that a grey width modelling error alone cannot fully explain the differences observed between the low-order modes experimental and simulated linearity curves.
            The origin of the low-order discrepancy therefore remains unidentified, and further investigation is needed. However, this mismatch is confined to the lowest-order modes and to large input amplitudes. For the majority of modes, and in the small-amplitude regime where a closed loop operates, the experimental linearity curves agree well with the numerical twin. These results provide confidence that the current setup can operate in closed loop.
    
        \subsection{Closed-loop operation}
        
            \begin{table*}[t]
                \centering
            
                \renewcommand{\arraystretch}{1.15}
                \setlength{\tabcolsep}{4pt}
            
                \begin{subtable}[t]{0.48\textwidth}
                    \centering
                    \small
                    \caption{Closed-loop parameters}
                    \label{tab:param_cl}
            
                    \begin{tabular}{@{}ll@{}}
                        \toprule
                        \textbf{Parameter} & \textbf{Value} \\
                        \midrule
                        Grey area width (diameter) & $5.51\,\lambda/D$ \\
                        Loop equivalent frequency & \SI{1000}{\hertz} \\
                        Number of controlled modes & 342 \\
                        Integrator gain & 0.7 \\
                        Delay & 1 frame \\
                        \bottomrule
                    \end{tabular}
                \end{subtable}
                \hfill
                \begin{subtable}[t]{0.48\textwidth}
                    \centering
                    \small
                    \caption{Atmospheric turbulence parameters}
                    \label{tab:param_turbulence}
            
                    \begin{tabular}{@{}ll@{}}
                        \toprule
                        \textbf{Parameter} & \textbf{Value} \\
                        \midrule
                        Telescope diameter & \SI{2}{\metre} \\
                        Fried parameter $r_0$ & \SI{12.7}{\centi\metre} at \SI{500}{\nano\metre}\\
                        Layer altitudes & $(0,\,1,\,5,\,10,\,12)$ km \\
                        Fractional $r_0$ & $(0.45,\,0.10,\,0.10,\,0.25,\,0.10)$ \\
                        Wind speed per layer & $(5,\,4,\,8,\,10,\,2)$ \si{\metre\per\second} \\
                        Wind direction per layer & $(0,\,72,\,144,\,216,\,288)~^\circ$ \\
                        \bottomrule
                    \end{tabular}
                \end{subtable}
            
                \caption{Parameters used for the closed-loop measurements.}
                \label{tab:simulation_parameters}
            \end{table*}
            
            The experimental parameters chosen for closing the loop and for computing the atmospheric phase screens are described by \cref{tab:param_cl} and \cref{tab:param_turbulence}, respectively. Because our setup uses an SLM and a standard computer as real-time controller (RTC), it runs only at about 5 Hz in closed loop, far below typical AO loop frequencies (several hundred Hz to a few kHz). To emulate a faster loop, we generate the turbulent phase screens with a temporal sampling of 1 ms, and apply the correction measured on screen n to screen n+1, meaning emulating a one-frame delay. The bench thus reproduces the discrete-time behaviour of a 1 kHz loop with a 1 ms delay, under the assumption that the turbulence is frozen during each frame. Intra-frame evolution during WFS integration is therefore not reproduced. For a wind-speed of 5 m/s, under the frozen flow hypothesis, a turbulent layer would shift by only 5 mm per frame, i.e. roughly 5\% of a sub-aperture for a 2 m telescope with 20 actuators across the pupil in a Fried geometry. This approximation is therefore reasonable, and we adopt it consistently on the bench and in simulation.
            
\begin{figure}
                \centering
                \includegraphics[width=\hsize]{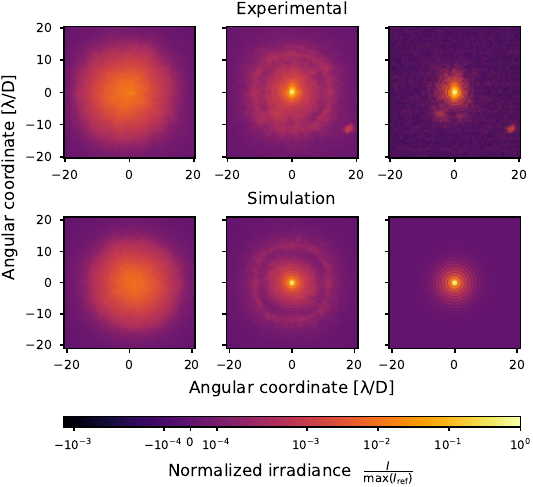}
                \caption{Point spread functions measured on Bi-O edge bench and computed with the numerical twin. The left column shows the open loop PSF, the central column the AO corrected PSF and the right column the reference PSF, acquired over a flat wavefront.}
                \label{fig:cl_visual}
            \end{figure}

            \Cref{fig:cl_visual} shows the open loop, closed loop and reference PSF (over a flat wavefront) we obtained after averaging over 1000 iterations, both experimentally and in simulation. The experimental data are normalised by the maximum value of the experimental reference PSF, whereas the simulated data are normalised by the maximum value of the simulated reference PSF. Experimental and simulated measurements are in close agreement, exhibiting a similar level of correction. Some instrumental artefacts are visible in the experimental data: two ghosts within the correction zone and a stronger one outside of the correction zone, at the bottom right. We can also notice a slight blur of the experimental PSF along the vertical direction, both in the closed loop and reference PSF, where the first zero ring appears much brighter than in the horizontal direction. We suspect that this blur comes from the fact that our SLM is constantly internally refreshing the phase pattern it displays one row at a time, causing a small tilt vibration in the direction orthogonal to the SLM rows.
            
\begin{figure}
                \centering
                \includegraphics[width=0.8\hsize]{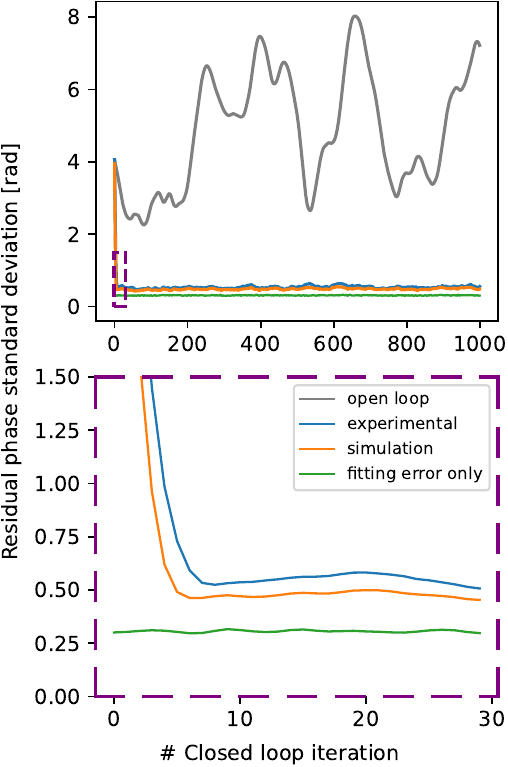}
                \caption{Experimental and simulated open-loop and residual phase standard deviation as a function of the closed-loop iteration. The bottom plot provides a zoomed-in view of the bootstrap iterations.}
                \label{fig:cl_res}
            \end{figure}

\begin{figure}
                \centering
                \includegraphics[width=0.8\hsize]{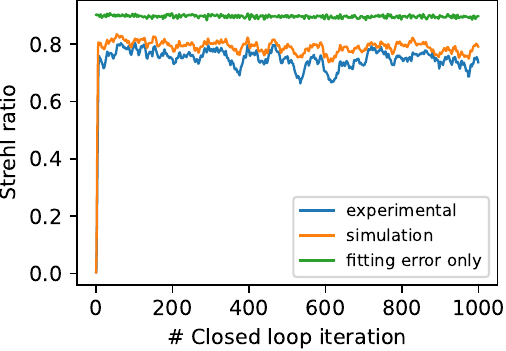}
                \caption{Experimental and simulated Strehl ratio in closed loop as a function of the closed loop iteration.}
                \label{fig:cl_sr}
            \end{figure}

            \Cref{fig:cl_res,fig:cl_sr} show the residual phase standard deviation and Strehl ratio, respectively, as a function of the closed-loop iteration. Since the residual phase screens are directly available in our setup, both quantities were derived from them rather than from measured PSFs, avoiding potential biases from non-common-path aberrations and image-plane vibrations. The Strehl ratio was estimated at each iteration from a synthetic PSF reconstructed from the corresponding residual phase screen, using a PSF reconstructed over a flat-wavefront as reference.
            
            The experimental mean Strehl ratio is $75\%$ and the simulated mean Strehl ratio is $79\%$. This slight performance decrease is expected, given the various instrumental artefacts discussed earlier which are not included in the simulations. Nevertheless, good overall agreement is again observed between experimental and simulated performance. The mean Strehl ratio considering only the fitting error is $89\%$. Apart from the fitting error, the main sources of error are the temporal error, which reduces the Strehl ratio to $84\%$ according to the analytical error budget, and the non-linearity errors, such as those induced by the optical gains~\citep{chambouleyron2020}, which were not estimated in this study.
            
\begin{figure}
                \centering
                \includegraphics[width=0.8\hsize]{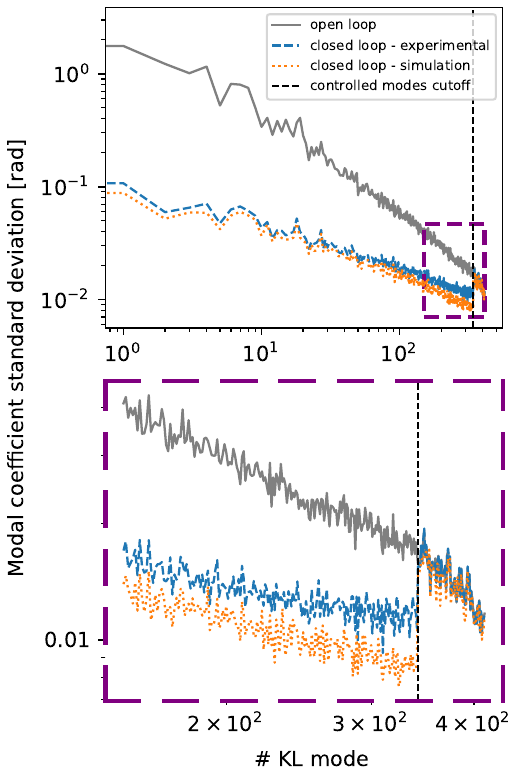}
                \caption{Experimental and simulated open and closed loop modal coefficients standard deviation. The bottom plot provides a zoomed-in view of the modal cutoff.}
                \label{fig:cl_modal_std}
            \end{figure}

            \Cref{fig:cl_modal_std} shows the standard deviation of the injected and residual modal coefficients, together with the modal cutoff. The very high-order modes, close to the modal cutoff, are slightly less well corrected experimentally than in the simulation. Although this was not investigated in detail, we identified two possible causes for this decrease in performance. First, the experimental system operates at slightly higher optical gains than the simulated one due to the lower correction quality. Second, small mis-registrations between the experimental calibration and closed-loop operation may be present, which would affect the correction of the highest spatial frequencies more strongly. Importantly, the overall correction remains highly effective, as this representation shows that all modes within the chosen control basis are effectively corrected during closed-loop operation. These results validate that our Bi-O edge prototype can operate in closed loop under realistic turbulence conditions.
            
    \section{Conclusion and perspectives}
    \label{sec:perspectives}
    
        The prototype bench we built allowed us to perform the first experimental validation of the Bi-O edge sensor. The experimentally measured sensitivities to photon-noise reached levels close to the theoretical limit for the Bi-O edge filtering. We developed a numerical twin of our experiment and observed an excellent agreement between the predictions of this numerical model and the experimental measurements for the sensitivity to photon- and readout-noise, the dynamic range assessment, and the closed-loop tests realised under realistic dynamic turbulence.
        
        Building this first Bi-O edge prototype has also been critical to assess whether the technical implementation investigated here is compatible with future on-sky deployment. We identified that the use of Wollaston prisms to split the polarisations was not compatible with broadband operation, but that they could be replaced with pairs of beam splitter cubes. We plan to perform these tests on the EKARUS AO research platform~\citep{heritier2026ekarus} installed on the Copernico telescope at the Asiago Astrophysical Observatory in Italy.
        
        On the theoretical side, several aspects of the Bi-O edge concept require further investigation. Any meaningful comparison of sensitivity between two sensors must be made at equal dynamic range. The static filtering of the Bi-O edge, which consists of a linear intensity ramp, is not strictly equivalent to the dynamic modulation of the modulated pyramid. Consequently, it is possible that the dynamic ranges of these two sensors differ. A rigorous comparison of the dynamic ranges of both sensors remains to be established. Such a comparison is non-trivial, as the dynamic range of a wavefront sensor can be characterised in several ways, through linearity curves, reconstruction error computations for turbulent power spectral densities of increasing strength, optical gain estimates or full closed loop simulations. To date, no set of parameters has been identified for which the Bi-O edge and the modulated pyramid can be considered to operate with the exact same dynamic range, making a rigorous sensitivity comparison difficult. For low-order modes, the modulated pyramid exhibits a behaviour close to a gradient sensor. Therefore, it could be relevant to explore a transmission ramp on the amplitude of the electric field rather than on the intensity for the Bi-O edge grey area profile, exploiting the Fourier transform property that a ramp in amplitude corresponds to a derivative in the reciprocal space. Furthermore, \citet{verinaud2024b} showed that the information redundancy in the Bi-O edge measures can be exploited to perform super-resolved wavefront sensing~\citep{oberti2022}. In a future paper, we aim to experimentally validate this approach and provide a comprehensive mathematical description of the super-resolution capabilities of both the Bi-O edge and pyramid wavefront sensors.
        
        Finally, this experimental validation demonstrates the potential of the Bi-O edge as a wavefront-sensing solution for future XAO instruments on ELTs, particularly as a first-stage wavefront sensor for high-contrast imaging instruments such as the ELT Planetary Camera and Spectrograph~\citep{kasper2021}.

    \section*{Data Availability}
    
        The source code for producing the figures of this article is available at
        \href{https://github.com/FanchLeroux/biolabval}{\texttt{github.com/FanchLeroux/biolabval}}. The experimental data required to run these codes are available at \href{https://doi.org/10.5281/zenodo.24111909}{\texttt{doi.org/10.5281/zenodo.24111909}}.

    \begin{acknowledgements}
        The authors are grateful to Frédéric Zamkotsian for his insightful contributions to this work, and Patrick Blanchard for manufacturing the wavefront sensing camera mount and physical pupil used in the Bi-O edge prototype bench. We also thank the anonymous reviewer for their comments, which have improved this work. ChatGPT was used for minor language and grammar improvements. All scientific content and interpretations were independently developed, reviewed, and validated by the authors. This work benefited from the support of the French National Research Agency (ANR) with the Programme Investissement Avenir F-CELT (ANR-21-ESRE-0008), PEPR ORIGINS (XAO-WFS ANR-22-EXOR-00062 and COMPACT SPECTROGRAPH ANR-22-EXOR-0006), the ANR-DGA-AID ASTRID program (ANR-25-ASTR-0015), the CNRS-IRP GALILEAO program, the Action Spécifique Haute Résolution Angulaire (ASHRA) of CNRS/INSU co-funded by CNES, the French government under the France 2030 investment plan (cassiopée project) and the Initiative d’Excellence d’Aix-Marseille Université A*MIDEX, program number AMX-22-RE-AB-151.
    \end{acknowledgements}
    
    \bibliographystyle{bibtex/aa}
    \bibliography{references.bib}

    \begin{appendix}

    \twocolumn[{%
        \section{Hardware characteristics}
            
            The hardware used for the Bi-O edge prototype bench and its main characteristics are presented in \cref{tab:hardware_datasheets}.
            
            \par\vspace{1em}
            \begin{minipage}{\textwidth}
                \captionsetup{type=table}
                \centering
                \renewcommand{\arraystretch}{1.15}
                \setlength{\tabcolsep}{4pt}
            
                \begin{subtable}{0.31\textwidth}
                    \centering
                    \small
                    \caption{Laser source}
                    \label{tab:source_datasheet}
            
                    \begin{tabular}{@{}ll@{}}
                        \toprule
                        \textbf{Parameter} & \textbf{Value} \\
                        \midrule
                        Manufacturer & Thorlabs \\
                        Laser model & S1FC635 \\
                        Wavelength & \SI{635}{\nano\metre} \\
                        Fibre model & SM600 \\
                        Fibre type & Single-mode \\
                        \bottomrule
                    \end{tabular}
                \end{subtable}
                \hfill
                \begin{subtable}{0.31\textwidth}
                    \centering
                    \small
                    \caption{Spatial light modulator}
                    \label{tab:slm_datasheet}
            
                    \begin{tabular}{@{}ll@{}}
                        \toprule
                        \textbf{Parameter} & \textbf{Value} \\
                        \midrule
                        Manufacturer & Meadowlark \\
                        Model & HSP1920-488-800-HSP8 \\
                        Resolution & $1920 \times 1152$ \\
                        Pixel pitch & \SI{9.2}{\micro\metre} \\
                        Active area & $17.6 \times 10.7$~\si{\milli\metre} \\
                        Phase stroke & $2\pi\,\si{\radian}$ \\
                        Encoding & 8-bit (256 levels) \\
                        \bottomrule
                    \end{tabular}
                \end{subtable}
                \hfill
                \begin{subtable}{0.31\textwidth}
                    \centering
                    \small
                    \caption{Wavefront sensing camera}
                    \label{tab:wfs_datasheet}
            
                    \begin{tabular}{@{}ll@{}}
                        \toprule
                        \textbf{Parameter} & \textbf{Value} \\
                        \midrule
                        Manufacturer & Hamamatsu \\
                        Model & ORCA-Flash4.0 V2 \\
                        Resolution & $2048 \times 2048$ \\
                        Pixel pitch & \SI{6.5}{\micro\metre} \\
                        Sensor size & $13.3 \times 13.3$ \si{\milli\metre} \\
                        Detector type & CMOS \\
                        \bottomrule
                    \end{tabular}
                \end{subtable}
            
                \vspace{0.4cm}
            
                \begin{subtable}{0.31\textwidth}
                    \centering
                    \small
                    \caption{Focal plane camera}
                    \label{tab:focal_datasheet}
            
                    \begin{tabular}{@{}ll@{}}
                        \toprule
                        \textbf{Parameter} & \textbf{Value} \\
                        \midrule
                        Manufacturer & Thorlabs \\
                        Model & Zelux CS165MU \\
                        Resolution & $1440 \times 1080$ \\
                        Pixel pitch & \SI{3.45}{\micro\metre} \\
                        Sensor size & $4.9 \times 3.7$ \si{\milli\metre} \\
                        Detector type & CMOS \\
                        \bottomrule
                    \end{tabular}
                \end{subtable}
                \begin{subtable}{0.31\textwidth}
                    \centering
                    \small
                    \caption{Bi-O edge mask characteristics}
                    \label{tab:bioedge_mask_datasheet}
            
                    \begin{tabular}{@{}ll@{}}
                        \toprule
                        \textbf{Parameter} & \textbf{Value} \\
                        \midrule
                        Manufacturer & ColorLink Japan, Ltd. \\
                        Extent & $10 \times 5$~\si{\milli\metre} \\
                        HWP pitch & \SI{10}{\micro\metre} \\
                        Grey area diameter & \SI{240}{\micro\metre} — $5.51\,\lambda/D$ \\
                        Grey area profile & Linear \\
                        \bottomrule
                    \end{tabular}
                \end{subtable}
                \hspace{0.3cm}
                \begin{subtable}{0.31\textwidth}
                    \centering
                    \small
                    \caption{Polarisation components}
                    \label{tab:polar_datasheet}
            
                    \begin{tabular}{@{}ll@{}}
                        \toprule
                        \textbf{Component} & \textbf{Reference} \\
                        \midrule
                        W1 & Thorlabs WPQ10 \\
                        W2 & Thorlabs WPM10 \\
                        HWP & Thorlabs AHWP10M-600 \\
                        \bottomrule
                    \end{tabular}
                \end{subtable}
                \caption{Main hardware characteristics of the experimental setup.}
                \label{tab:hardware_datasheets}
            \end{minipage}
            \par\vspace{2em}
        }]
    
        \section{Impact of a retardance error on the Bi-O edge grey width profile}
        \label{app:retardance_error}
            
            A deviation from half-wave retardance in the Bi-O edge mask HWPs will modify the Bi-O edge filtering profile. We derive here an analytical expression for this modification, used to model accurately our prototype bench with our numerical twin. We consider a linearly polarised input, an HWP with a slight retardance error and an analyser collinear with the input light polarisation direction. We want to know the transmission of this optical system as a function of the angle between the HWP fast axis and the input light polarisation direction $\theta$, and the HWP retardance error $\varepsilon$.
            
            We write the problem under the Jones formalism~\citep{collett2005}. The input light is polarised along the x-direction, so its Jones vector is given by \cref{eq:jones_vector_fully_polarised_input}: 
            \begin{equation}
                E_{in}=\begin{pmatrix}1\\0\end{pmatrix}
                \label{eq:jones_vector_fully_polarised_input}
            \end{equation}
            The Jones matrix for a wave plate of retardance $\Delta=\pi+\varepsilon$ and fast-axis orientation with respect to the x-axis $\theta$ is given by \cref{eq:jones_matrix_hwp}:
            \begin{equation}
                J_{\mathrm{WP}}(\theta, \varepsilon)=R(-\theta)\begin{pmatrix}1 & 0 \\ 0 & \mathrm{e}^{i\Delta}\end{pmatrix}R(\theta),
                \label{eq:jones_matrix_hwp}
            \end{equation}
            where $R(\theta)$ is the rotation matrix: 
            \begin{equation}
                R(\theta)=\begin{pmatrix}\cos(\theta) & \sin(\theta)\\-\sin(\theta) & \cos(\theta)\end{pmatrix}.
            \end{equation}
            The Jones matrix for an analyser collinear with the x-axis is given by \cref{eq:jones_linear_polariser}:
            \begin{equation}
                J_{\mathrm{analyser}}=\begin{pmatrix}1 & 0 \\ 0 & 0\end{pmatrix}.
                \label{eq:jones_linear_polariser}
            \end{equation}
            
            The transmission $T$ of the setup as a function of $\theta$ and $\varepsilon$ is then given by \cref{eq:jones_transmission}:
            \begin{equation}
            \begin{aligned}
            T(\theta, \varepsilon)
            &= \left|J_{\mathrm{analyser}}J_{\mathrm{WP}}(\theta, \varepsilon)E_{\mathrm{in}}\right|^2 \\
            &= 1-\frac{1}{2}\sin^2(2\theta)\left(1+\cos(\varepsilon)\right).
            \end{aligned}
            \label{eq:jones_transmission}
            \end{equation}
            
            For ideal HWPs, $\varepsilon=0$. In order to get a linear transmission profile ranging from $T_{\min}=0$ (light is fully blocked) to $T_{\max}=1$ (light is fully transmitted) with respect to the spatial coordinate $r\in[0,1]$, the focal plane should be tiled with HWPs with fast axis angle $\theta(r)=\frac{1}{2}\arccos(\sqrt{r})$. Substituting this expression for $\theta$ in \cref{eq:jones_transmission} gives the transmission profile as a function of the spatial coordinate $r$ and the retardance error $\varepsilon$ (\cref{eq:T_final}): 
            \begin{equation}
                T(r,\varepsilon)=\frac{1}{2}-\frac{\cos(\varepsilon)}{2}+r(\frac{1}{2}+\frac{\cos(\varepsilon)}{2}).
                \label{eq:T_final}
            \end{equation}
            
            Thus, the retardance error preserves the linear transmission profile, while increasing the minimum transmission from $T_{\min}=0$ to $T_{\min}=\frac{1-\cos(\varepsilon)}{2}$, reducing the slope from $\frac{\mathrm{d}T}{\mathrm{d}r}=1$ to $\frac{\mathrm{d}T}{\mathrm{d}r}=\frac{1+\cos\varepsilon}{2}$, and keeping the maximum transmission unchanged at $T_{\max}=1$. The polarisation leakage quantity used in this article to model the Bi-O edge mask is simply this $T_{\min}(\varepsilon)$ value. For our prototype, the manufacturer measured a polarisation leakage $L_{\mathrm{pol}}=4.97\%$ at \SI{635}{\nano\metre}, corresponding to a retardance error $\varepsilon=\arccos(1-2L_{\mathrm{pol}})=$~\SI{0.45}{\radian}.
    
        \section{Bi-O edge signals normalisation under unknown partially polarised illumination}
        \label{app:pplight}
            
            This section describes how the Bi-O edge can operate on partially polarised light with an unknown polarisation state. The effect of partial polarisation of the input wavefront sensing light will be to modify the relative distribution of the light between the two output channels of W1 with respect to the calibration situation, where the flux is equally split. This imbalance can be compensated during the WFS signal normalisation prior to wavefront reconstruction. We usually normalize the entire WFS frame by the total flux according to \cref{eq:santard_normalisation}:
            \begin{equation}
            I_{\textrm{norm}}(\phi)=
            \frac{I(\phi)}
            {\displaystyle\sum_{\mathbf{p}}I(\phi,\mathbf{p})},
            \label{eq:santard_normalisation}
            \end{equation}
            where $I(\phi,\mathbf{p})$ denotes the WFS frame at each pixel $\mathbf{p}$. The differential intensities $\Delta I(\phi)$ are then obtained by subtracting the reference intensities according to \cref{eq:ref_intensities_substraction}:
            \begin{equation}
                \Delta I(\phi) = I_{\textrm{norm}}(\phi) - I_0,
                \label{eq:ref_intensities_substraction}
            \end{equation}
            We develop here another normalisation procedure to be insensitive to a change of light distribution between the two output channels of W1 that might occur between the calibration and the on-sky operation. Let $P_1$ and $P_2$ denote the two pairs of pupils, each pair corresponding to one of the two beams formed by W1. Instead of normalizing the entire image by its total flux as in \cref{eq:santard_normalisation}, we will normalise each pupil pair independently. The pixels belonging to pair $P_i$ are divided by twice the flux contained in that pair, as detailed in \cref{eq:alternative_normalisation}:
            \begin{equation}
            I_{\mathrm{norm}}(\phi,\mathbf{p})=
            \frac{I(\phi,\mathbf{p})}
            {2\displaystyle\sum_{\mathbf{p}^{\prime}\in P_i} I(\phi,\mathbf{\mathbf{p}^{\prime}})},
            \qquad \mathbf{p}\in P_i,\; i\in\{1,2\}.
            \label{eq:alternative_normalisation}
            \end{equation}
            
            With this normalisation, the interaction matrix obtained during calibration can be used with any partially polarised input. However, an unequal flux repartition after W1 implies that the SNR will be different for each pupil pair $P_{1}$ and $P_{2}$. Moreover, if the input light happens to be fully polarised along either the fast or slow axis of W1, all the WFS light will see only one of the two Bi-O edge filters, causing the wavefront sensing to be blind to the spatial frequencies aligned along the edge of this filter, as in a rooftop sensor, and therefore preventing closed-loop operation.
    
        \section{Impact of the Fourier mode orientation on pyramid and Bi-O edge sensitivity to photon noise}
        \label{app:sensi_fourier_modes_orientation}
        
\begin{figure}[ht]
                \centering
                \includegraphics[width=0.95\hsize]{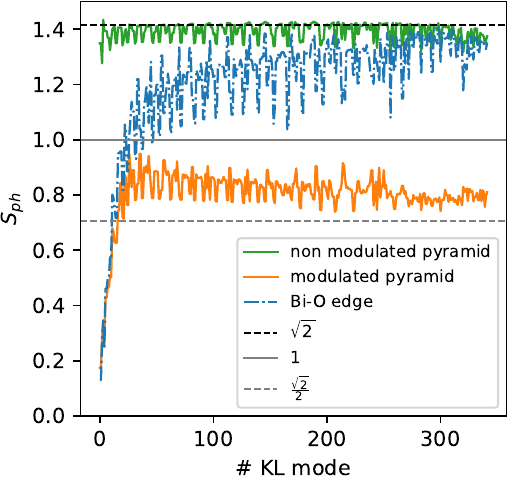}
                \caption{Simulated unmodulated pyramid, modulated pyramid and Bi-O edge photon-noise sensitivities for the KL modal basis.}
                \label{fig:pybio_kl}
            \end{figure}

\begin{figure*}[ht]
                \centering
                \begin{minipage}[t]{0.44\textwidth}
                    \centering
                    \includegraphics[width=\linewidth]{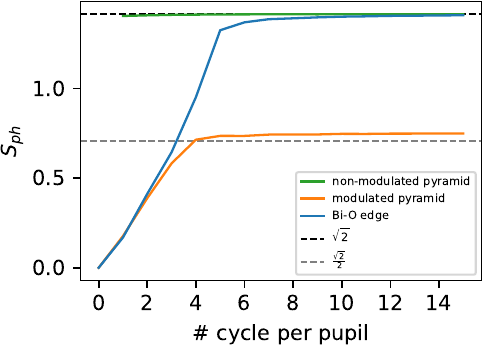}
                    \caption{Simulated unmodulated pyramid, modulated pyramid and Bi-O edge photon-noise sensitivities for diagonal Fourier modes.}
                    \label{fig:pybio_diag}
                \end{minipage}
                \hfill
                \begin{minipage}[t]{0.44\textwidth}
                    \centering
                    \includegraphics[width=\linewidth]{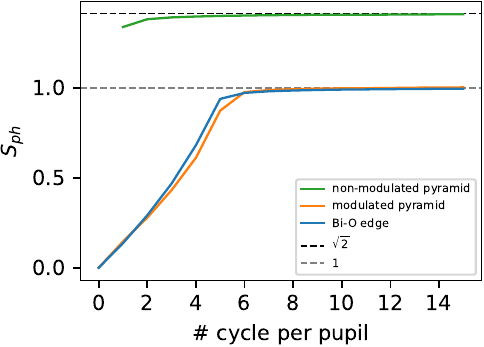}
                    \caption{Simulated unmodulated pyramid, modulated pyramid and Bi-O edge photon-noise sensitivities for vertical Fourier modes.}
                    \label{fig:pybio_vert}
                \end{minipage}
            \end{figure*}

            This section provides a sensitivity to photon noise comparison between the unmodulated pyramid, the modulated pyramid and the Bi-O edge. In this example, the modulation diameter of the modulated pyramid and the grey width of the Bi-O edge are set to $5\,\lambda/D$. \Cref{fig:pybio_kl} shows the sensitivity curves for each sensor for the KL modal basis, which spans the full phase space. The same curves are shown for Fourier modes oriented at $45^\circ$ with respect to the vertical edge of the pyramid or Bi-O edge mask (diagonal Fourier modes) in \cref{fig:pybio_diag}, and for Fourier modes aligned with this edge (vertical Fourier modes) in \cref{fig:pybio_vert}. For both the modulated pyramid and the Bi-O edge, a significant loss in sensitivity to low-order modes is observed compared to the unmodulated pyramid. This sensitivity loss results from the dynamic circular modulation of the modulated pyramid and the static filtering introduced by the Bi-O edge grey area, both of which trade sensitivity for an increased linear range for these modes. 
            
\begin{figure*}[ht]
                \centering
                \includegraphics[width=0.94\textwidth]{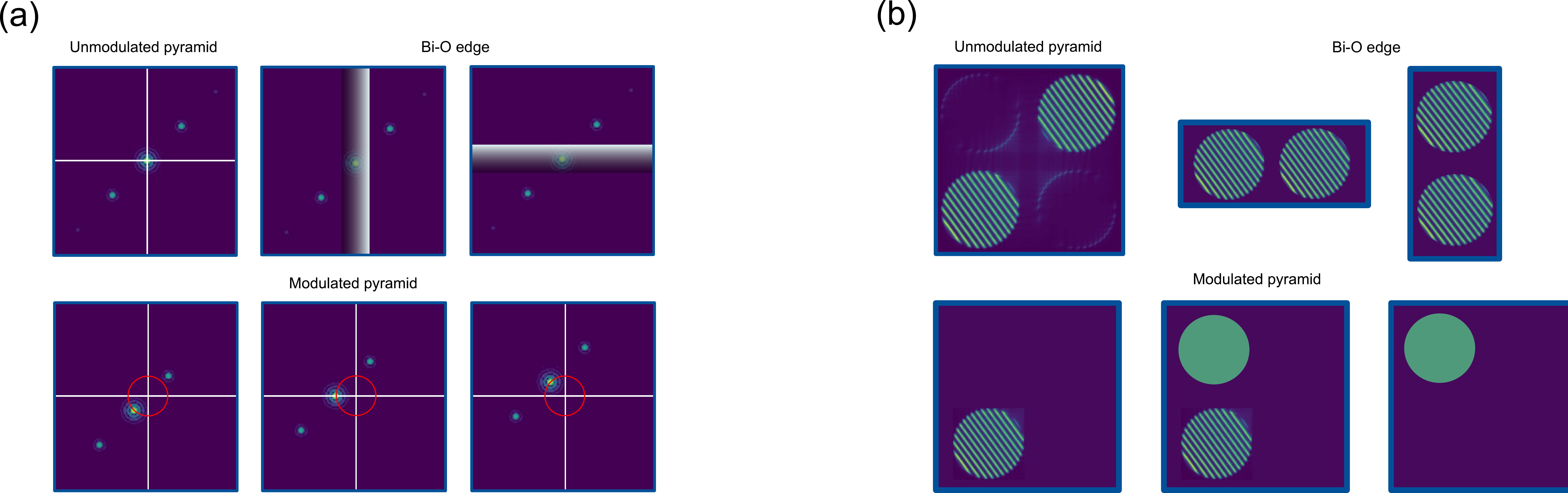}
                \caption{Irradiance for the unmodulated pyramid, modulated pyramid, and Bi-O edge, for a high-order diagonal Fourier mode, in the focal plane (a) and in the detector plane (b), illustrating the sensitivity loss happening for these modes in the modulated pyramid. In both (a) and (b), the three images in the lower part of the figure correspond to three particular modulation points across the modulation circle (red circle). In the last image it can be seen that the core of the PSF becomes isolated from both satellite speckles and no signal is created. For any high-order diagonal Fourier mode, this occurs during half of the modulation circle, causing part of the sensitivity loss. The other cause of the sensitivity decrease with respect to the unmodulated pyramid or Bi-O edge case is the fact that even when signal is created by the modulated pyramid, only one of the two speckle is interfering with the core of the PSF.}
                \label{fig:bio_py_fp_appendix}
            \end{figure*}

            For diagonal Fourier modes, \cref{fig:pybio_diag} shows that for the modulated pyramid, the sensitivity also decreases for the high-order modes, whereas for the Bi-O edge it still reaches $\sqrt{2}$, the theoretical limit for a FKE test. \Cref{fig:bio_py_fp_appendix} aims to provide an illustration of the physics at play. A pure sinusoidal phase aberration in the pupil plane produces two symmetric satellite speckles around the PSF core in the focal-plane irradiance. For all the sensors considered here, the phase information is encoded as intensity variations in a conjugate pupil plane by making the PSF core interfere independently with each satellite speckle through FKE Fourier-filtering. However, for high-order diagonal Fourier modes, the modulated pyramid will not create signal during the full modulation circle. Indeed, during half the modulation circle, the core of the PSF gets isolated from both satellite speckles and therefore no signal is created. This is the first mechanism causing a sensitivity decrease for the modulated pyramid with respect to the Bi-O edge and the unmodulated pyramid. Moreover, even when signal is created with the modulated pyramid, only one of the two speckles is interfering with the core of the PSF, whereas for the Bi-O edge and the unmodulated pyramid, both speckles contribute to the signal $100\%$ of the time, causing another sensitivity loss for the modulated pyramid.
            
\begin{figure*}[ht]
                \centering
                \includegraphics[width=0.94\textwidth]{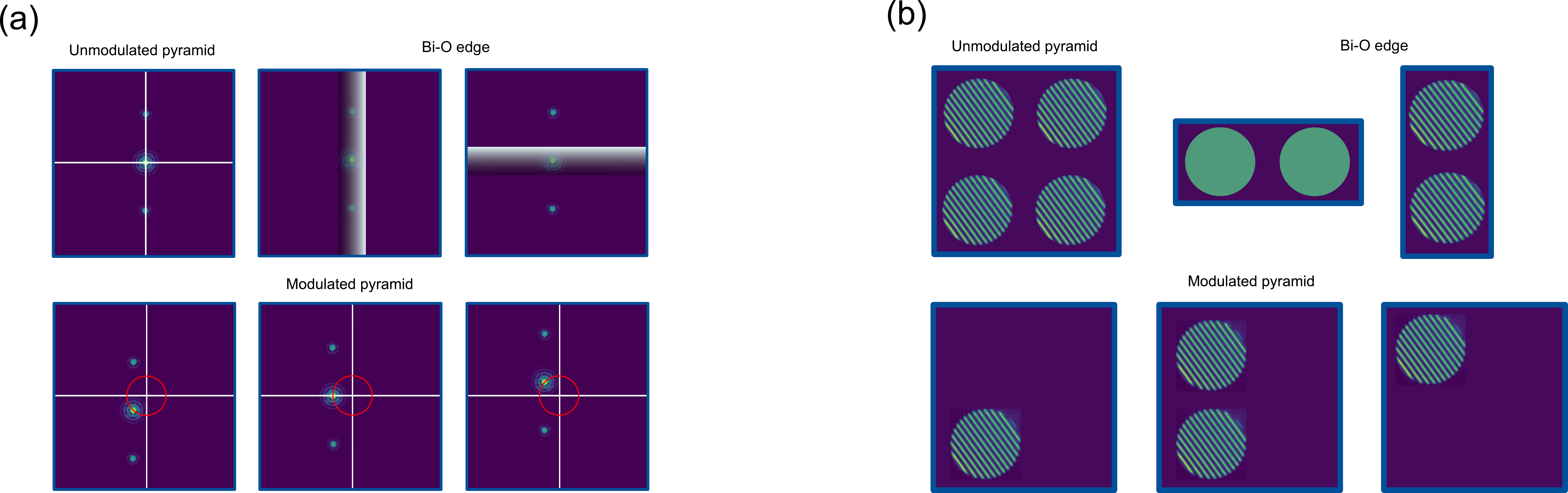}
                \caption{Irradiance for the unmodulated pyramid, modulated pyramid, and Bi-O edge, for a high-order vertical Fourier mode, in the focal plane (a) and in the detector plane (b). In both (a) and (b), the three images in the lower part of the figure correspond to three particular modulation points across the modulation circle (red circle). For Fourier modes aligned with the pyramid or Bi-O edge mask edges, no signal is created by one of the two Bi-O edge filters (the one with the edge collinear to the spatial frequency), causing a sensitivity decrease. For the modulated pyramid, this does not occur, bringing the sensitivities of both sensors to the same level for these modes.}
                \label{fig:bio_py_fp_vertical_appendix}
            \end{figure*}

            In the case of vertical Fourier modes, \cref{fig:pybio_vert} indicates that the modulated pyramid and the Bi-O edge exhibit similar sensitivity to photon noise levels. This specific case is illustrated by \cref{fig:bio_py_fp_vertical_appendix}. One can see that when the phase aberration is aligned with one of the edges of the Bi-O edge, no signal is created by one of the two Bi-O edge filters (the one with the aligned edge), causing a sensitivity decrease. For the modulated pyramid, this phenomenon does not occur, bringing the sensitivities of the two sensors to similar levels for these modes.
            
            The full phase space contains Fourier modes of all orders and orientations. However, most of these modes can be considered to behave more like diagonal Fourier modes than like vertical Fourier modes. \Cref{fig:pybio_kl} supports that statement, showing that the Bi-O edge sensitivity to photon noise for high-order KL modes is higher than the one of the modulated pyramid, approaching the sensitivity level of $\sqrt{2}$ reached by the unmodulated pyramid.
            
            \FloatBarrier
            \clearpage
        
        \section{Bi-O edge pupils imaging after the Wollaston prisms}
        \label{app:talbot}
        
\begin{figure}[ht]
                \centering
                \includegraphics[width=\hsize]{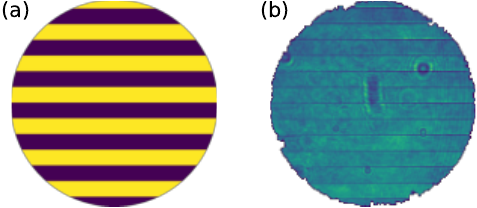}
                \caption{Figure (a) shows the binary phase pattern applied on the SLM when aligning the WFS detector in the pupil plane. Yellow regions introduce a phase shift of $\pi$ with respect to the purple regions. Figure (b) shows the irradiance recorded on the detector when the Bi-O edge mask and both Wollaston prisms are removed from the optical path.}
                \label{fig:talbot_effect_no_w}
            \end{figure}

            This section illustrates the pupil imaging challenge we encountered in the Bi-O edge prototype bench due to the use of Wollaston prisms as PBSs. To align our WFS detector precisely in the pupil plane, we removed the Bi-O edge mask and applied a binary (0 or $\pi$) stripe pattern on the SLM. Because this pattern is supposed to affect only the phase of the light, it should not be visible on the detector if it is well aligned in a pupil plane, meaning a plane optically conjugated with the SLM. \Cref{fig:talbot_effect_no_w} shows the applied phase pattern and the corresponding irradiance for the best detector positioning when the Wollaston prisms W1 and W2 are removed from the optical path. Although the pupil-plane irradiance should be unaffected by the phase displayed on the SLM, dark zones can be observed at the locations of the $0$-to-$\pi$ phase transitions. These abrupt phase discontinuities introduce high-spatial-frequency components that extend beyond the spatial-frequency range transmitted by the finite apertures of the downstream optics, resulting in the observed irradiance variations.
            
\begin{figure}[ht]
                \centering
                \includegraphics[width=0.82\hsize]{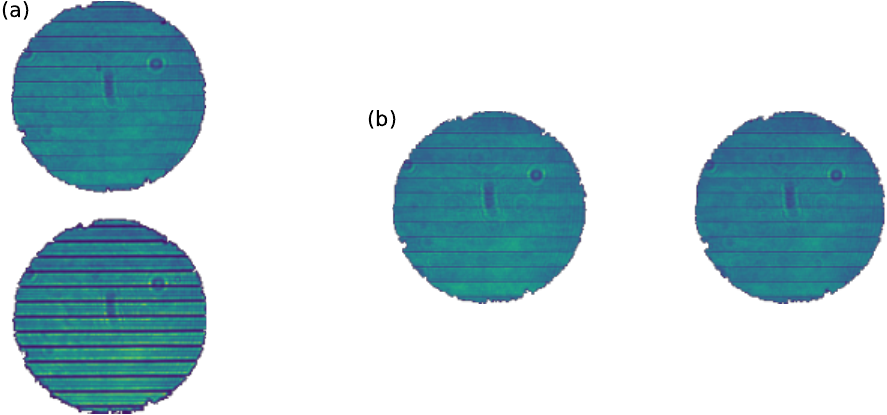}
                \caption{Figure (a) shows the recorded irradiance when only W1 is in the optical path. Figure (b) shows the recorded irradiance when only W2 is in the optical path. For both measurements, the detector has been placed in the best focus for one of the two beams.}
                \label{fig:talbot_effect_w1_or_w2}
            \end{figure}

\begin{figure}[ht]
                \centering
                \includegraphics[width=\hsize]{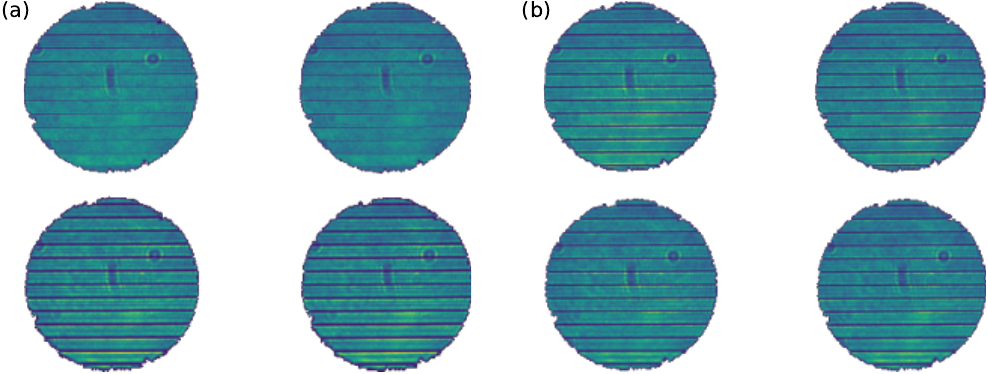}
                \caption{Figures (a) and (b) show the recorded irradiance when W1 and W2 are in the optical path. In Figure (a), the detector is placed at the best focus for one of the four beams (top left pupil), whereas in Figure (b) the detector is placed at an average position between each pupil best focus. The Figure (b) configuration was the baseline for all the experimental results presented in this paper.}
                \label{fig:talbot_effect_w1_and_w2}
            \end{figure}

            When putting back the Wollaston prisms, positioning the detector exactly in the pupil plane for all the beams simultaneously was no longer possible, since each of the prisms introduces a small differential defocus between their output channels (see \cref{fig:Wollaston_opd}). \Cref{fig:talbot_effect_w1_or_w2} illustrates this effect. It consists of the irradiances recorded by the detector when either W1 or W2 is in the optical path. Each time, the detector is aligned in the best focus for one of the two pupils. We observed that W1 introduces much more differential focus than W2. This can be explained by the fact that W1 is placed between L3 and L4 and therefore at a finite distance from the pupil, whereas W2 is placed between L4 and L5, in a space where the pupil is at infinity. \Cref{fig:talbot_effect_w1_and_w2} shows the irradiance in the detector plane when both Wollaston prisms are placed in the optical path, with the detector aligned at the best focus for one pupil, or at an average position between each pupil best focus. We selected this latter configuration for aligning the Bi-O edge prototype bench and acquiring the experimental results presented in this study.
            
            \FloatBarrier
            \clearpage

    \end{appendix}
    
\end{document}